\documentclass[12pt]{article}

\usepackage[utf8]{inputenc}
\usepackage[english]{babel}
\usepackage[margin=1in,letterpaper]{geometry}
\usepackage{amsmath}
\usepackage{amssymb}
\usepackage[version=4]{mhchem}
\usepackage{siunitx}
\usepackage{booktabs}
\usepackage{tabularx}
\usepackage{array}
\usepackage{threeparttable}
\usepackage{xcolor}
\usepackage{graphicx}
\usepackage{float}
\usepackage{placeins} 
\usepackage{pdfpages}
\usepackage[final]{hyperref}
\hypersetup{
  colorlinks=true,
  linkcolor=blue,
  citecolor=blue,
  urlcolor=blue
}
\usepackage{csquotes}
\usepackage[style=numeric,sorting=none,backend=biber]{biblatex}
\title{Oxygen and hydrogen interactions at native vacancy complexes in TiN and CrN: a first-principles study}

\author{
\normalsize Barsha Bhattacharjee$^{a,b}$ and Emilia Olsson$^{a,b}$\\[0.4em]
\parbox{0.9\textwidth}{\centering
\footnotesize
$^{a}$ Institute of Theoretical Physics, University of Amsterdam, Science Park 904, 1098 XH Amsterdam, Netherlands\\
$^{b}$ Advanced Research Center for Nanolithography, Science Park 106, 1098 XG Amsterdam, Netherlands
}
}

\date{}

\begin{document}
\maketitle
\begin{abstract}

TiN and CrN coatings contain native vacancies and may incorporate oxygen and hydrogen during growth or exposure. Density functional theory (DFT) calculations examine how substitutional oxygen affects hydrogen binding and incorporation at metal vacancies ($V_{\mathrm{TM}}$), nitrogen vacancies ($V_{\mathrm N}$), and their complexes in bulk and on (001) surfaces. Bulk calculations consider up to six H atoms at nearest-neighbour N sites around a metal vacancy; surface calculations consider up to five H atoms at an $L0$ vacancy. In bulk, oxygen strongly associates with metal vacancies, particularly in CrN, but has little effect on single-H binding. Stronger binding at $V_{\mathrm{Cr}}$ than at $V_{\mathrm{Ti}}$ reflects a more favourable H-host interaction. Upon successive H addition, $V_{\mathrm{Ti}}+V_{\mathrm N}$ forms a short H-H pair at four H atoms, whereas the other bulk environments retain atomic H through six additions. At surfaces, oxygen strengthens single-H binding by 0.7-0.8~eV and can reverse the ordering of competing $V_{\mathrm{TM}}+\mathrm{O}_{\mathrm N}$ configurations after H incorporation. In TiN, H$_2$ forms at two, four, and five H atoms for $V_{\mathrm{Ti}}$, $V_{\mathrm{Ti}}+\mathrm{O}_{\mathrm N}$, and $V_{\mathrm{Ti}}+V_{\mathrm N}$, respectively. In CrN, H$_2$ forms only at $V_{\mathrm{Cr}}+\mathrm{O}_{\mathrm N}$, at five H atoms. These results provide atomistic insight into how vacancy type, oxygen association, and surface coordination influence hydrogen retention and H$_2$ formation in TiN and CrN coatings.

\end{abstract}

\section{Introduction}
\label{sec:introduction}
TiN and CrN are widely used as hard, wear-resistant protective coatings for cutting, forming, and other tribological applications \cite{Rebenne1994ReviewPerformance,Navinsek1997IndustrialTemperatures}. Their chemical stability and oxidation resistance are also important for coating performance at elevated temperature and in reactive environments \cite{Panjan1996OxidationTemperature,Kang2021CrNOxidation}. More specialised applications include coatings intended to reduce hydrogen
permeation \cite{Zhou2016MicrostructureSputtering,Liu2022FabricationCoatings, Fite2023HydrogenStudy}. In these applications, the coating often deviates from ideal stoichiometry. Deposition conditions and non-stoichiometry can generate native point defects,
while thermal and environmental exposure can introduce additional chemical species into the nitride lattice and near-surface region
\cite{Tsetseris2007PointDefectsTMN,Balasubramanian2018TMNDefects,Ren2019OxygenAdsorption}. Among these, oxygen and hydrogen are especially relevant since oxygen can enter through oxidation and oxynitride formation \cite{Wilhartitz2004CrOxynitride,Suzuki2013CrOxynitride,Kang2021CrNOxidation}, while hydrogen can be introduced under hydrogen-containing or humid conditions and interact with vacancy environments \cite{Oriani1970Trapping,Lu2005HydrogenVacancies}. Understanding how these species interact with the native defect structure is necessary to connect the atomistic chemistry of TiN and CrN with their behaviour under application-relevant conditions.

Rock-salt TiN and CrN can accommodate native point defects over a wide range of compositions. First-principles studies of transition metal nitrides have shown that the relative stability of metal and nitrogen vacancies depends on the composition and chemical environment \cite{Tsetseris2007PointDefectsTMN,Balasubramanian2018TMNDefects}. Point defects can also produce substantial local structural and electronic changes in CrN \cite{Bhattacharjee2025ElucidatingNitride}. Metal vacancies are especially relevant to the present problem because the removal of a metal atom changes the coordination of the surrounding N sublattice and creates additional localised free volume in an otherwise densely coordinated B1 lattice \cite{bhattacharjee2026nativevacancy}. Such sites can provide favourable environments for extrinsic defects incorporated into the coating. Native defects considered here are vacancies on the metal and nitrogen sublattices, while oxygen and hydrogen are treated as extrinsic species that can be introduced during film growth or subsequent environmental exposure. Oxygen can be incorporated into TiN and CrN through oxidation or oxynitride formation and is represented here as substitutional $\mathrm{O}_{\mathrm{N}}$, while hydrogen is considered as an incorporated interstitial or vacancy-associated species. The oxygen content of chromium oxynitride films can be controlled through the oxygen partial pressure during deposition, while residual oxygen has also been observed to alter the defect chemistry of CrN films \cite{Suzuki2013CrOxynitride,Shuang2026ResidualFilms}. During thermal or electrochemical exposure, oxygen is incorporated progressively before a fully developed oxide is formed. X-ray photoelectron spectroscopy of TiN has identified intermediate oxynitride environments during oxidation \cite{Milosv1995ElectrochemicalXPS,Panjan1996OxidationTemperature}. Oxygen incorporation retains the parent nitride structure, as seen in B1-type chromium oxynitrides, which persist over a finite oxygen-composition range \cite{Wilhartitz2004CrOxynitride,Suzuki2006InfluenceDeposition,Suzuki2013CrOxynitride}. First-principles and experimental work on TiN also show that oxygen point defects can form clustered configurations under relevant growth conditions \cite{Kumar2021ClusteringNitrides}. Importantly, oxygen incorporation can be coupled to native cation deficiency. Ti vacancies have been quantified in cubic Ti$_{1-\delta}$O$_x$N$_{1-x}$ films \cite{Ondracka2022AbFilms}, while residual oxygen in CrN has recently been associated with the stabilisation of Cr vacancies \cite{Shuang2026ResidualFilms}. Substitutional oxygen and native metal vacancies may coexist as part of the same defect environment, motivating an explicit treatment of their association.

At the atomic scale, H partitions between the mobile lattice sites and energetically favourable trapping environments \cite{Oriani1970Trapping}. Vacancies are well-established H traps, and first-principles calculations have shown that a single vacancy can accommodate multiple H atoms \cite{Lu2005HydrogenVacancies,Xing2014UnifiedVacancies}. In TiN, first-principles calculations have considered H and O incorporation and their interactions with intrinsic defects \cite{Tsetseris2008TrappingStudy}. More recently, calculations for sub-stoichiometric TiN and VN (vanadium nitride) have shown that the arrangement of nitrogen vacancies can substantially change both H trapping and diffusion \cite{Cui2025NitrideVacanciesH}. The H response of a nitride depends on the precise vacancy topology, including the combined $V_{\mathrm{TM}}+\mathrm{O}_{\mathrm N}$ environment when substitutional oxygen is associated with a metal vacancy. 

In the presence of a surface, first-principles calculations have shown that H and O interact differently with TiN(001) and CrN(001), including material-dependent adsorption and H surface diffusion \cite{Holec2017Nanobearing}. The initial oxidation of TiN(001) involves oxygen chemisorption and N-O exchange during the development of the oxidised surface \cite{Graciani2007InteractionProcess}. Subsequent theoretical studies have examined oxygen adsorption and oxidation on both TiN and CrN \cite{Ren2019OxygenAdsorption,Kang2021CrNOxidation}. More recent ab~initio thermodynamics calculations indicate that oxidised TiN(001) terminations can become favourable under humid-air conditions, while hydrogen-containing surface states become accessible in aqueous environments \cite{Deretzis2026TiNHumid}. However, near a free surface, oxygen can gain stability through association with a vacancy as well as segregation towards the surface. Evaluating these contributions separately allows the association of $\mathrm{O}_{\mathrm N}$ with $V_{\mathrm{TM}}$ to be distinguished from the effect of surface segregation.

The existing literature establishes the individual importance of native vacancies, oxygen incorporation, hydrogen trapping, and surface oxidation, but leaves their coupled behaviour in a well-defined vacancy environment unresolved. In particular, it remains unclear whether substitutional $\mathrm{O}_{\mathrm N}$ preferentially associates with a metal vacancy, whether this association strengthens or weakens H binding, and whether oxygen changes the preferred H coordination. A further unresolved question is how successive H incorporation changes the competition between localised atomic-H trapping and H$_2$-like molecular states in oxygen-containing and mixed-vacancy environments.

Here, we use density functional theory (DFT) to examine the coupled O-H-vacancy chemistry in bulk TiN and CrN and at their (001) surfaces. We first determine the association of substitutional $\mathrm{O}_{\mathrm N}$ with native metal vacancies and compare the resulting $V_{\mathrm{TM}}+\mathrm{O}_{\mathrm N}$ complexes with $V_{\mathrm{TM}}$ and the native $V_{\mathrm{TM}}+V_{\mathrm N}$ pair. We then quantify H binding and examine how the preferred atomic arrangements around the vacancy evolve during successive H incorporation. Association of $\mathrm{O}_{\mathrm N}$ with $V_{\mathrm{TM}}$ at the surface is evaluated separately from the thermodynamic tendency of oxygen to segregate towards the surface. By considering these effects within a consistent TiN-CrN comparison, we establish how oxygen incorporation, vacancy topology, and local coordination collectively influence hydrogen accommodation in the bulk and at nitride surfaces.

\section{Methodology}
\label{sec:methods}

All calculations were performed using density functional theory (DFT) as implemented in CP2K 2024.3 \cite{Kuhne2020CP2K:Calculations}. The electronic structure was described using the Gaussian and plane-wave (GPW) method in the Quickstep module \cite{VandeVondele2005Quickstep:Approach}, with the Perdew-Burke-Ernzerhof (PBE) exchange-correlation functional \cite{Perdew1996GeneralizedSimple,Perdew1997Generalized1996}, Goedecker-Teter-Hutter pseudopotentials \cite{Goedecker1996SeparablePseudopotentials,Hartwigsen1998RelativisticRn}, and DZVP-MOLOPT-SR-GTH basis sets \cite{VandeVondele2007GaussianPhases}. Spin polarisation was included throughout. In CrN, the Cr $3d$ states were treated using the Dudarev DFT+$U$ approach with $U_{\mathrm{eff}}=3$~eV \cite{Anisimov1991BandiI/i,Dudarev1998Electron-energy-lossStudy}, and the Corliss-type antiferromagnetic ordering was retained \cite{Corliss1960AntiferromagneticCrN}. The plane-wave and relative cutoffs were 700 and 60~Ry, respectively, with convergence criteria of 1 meV per atom. Electronic occupations were described using Fermi-Dirac smearing at 300~K, with an SCF convergence threshold of $10^{-6}$~Ha. Brillouin-zone sampling was restricted to the $\Gamma$ point for all bulk and surface supercells. Atomic positions were relaxed until the maximum residual force was below 0.02~eV\,\AA{}$^{-1}$.

Bulk TiN and CrN were represented by $4\times4\times4$ conventional B1 supercells containing 512 atoms. The equilibrium cell parameters were obtained from the pristine structures and retained during subsequent defect relaxations. Surface calculations employed 11-layer TiN(001) and CrN(001) slabs with a $4\times4$ lateral periodicity and 20~\AA{} of vacuum, with all atoms allowed to relax. The (001) orientation also enables direct comparison with previous first-principles studies of H and O interactions on TiN and CrN surfaces \cite{Holec2017Nanobearing}.

Defects are represented using simplified Kr\"oger-Vink-style notation \cite{Kroger1956RelationsSolids}, with $V_{\mathrm{TM}}$ and $V_{\mathrm{N}}$ denoting metal and nitrogen vacancies, respectively, and $\mathrm{O}_{\mathrm{N}}$ denoting oxygen substituting for nitrogen. Effective charges are omitted because the calculations consider neutral supercells. Throughout this work, the three principal defect environments considered are denoted as $V_{\mathrm{TM}}$, $V_{\mathrm{TM}}+\mathrm{O}_{\mathrm N}$, and $V_{\mathrm{TM}}+V_{\mathrm N}$. Surface configurations are labelled according to the layer containing the defect, with L0 denoting the surface layer and increasing layer index (L1, L2, \ldots) indicating increasing depth into the slab (i.e. more bulk-like). When the layer is specified directly in a defect symbol, the layer label is given as a superscript, for example $V_{\mathrm{Ti}}^{L0}$ for $V_{\mathrm{Ti}}$ in the surface layer. CrN defect calculations retained the two antiferromagnetic Cr sublattices, and energetic comparisons were made using the spin-sublattice-matched reference. The native vacancy environments examined here were selected on the basis of the vacancy-formation and association behaviour established in our preceding study of TiN and CrN \cite{bhattacharjee2026nativevacancy}. There, $V_{\mathrm{TM}}+V_{\mathrm N}$ was identified as the principal attractive mixed native-vacancy pair in both materials, with substantially stronger association in CrN. The first-neighbour mixed pair was the most strongly associated sampled $V_{\mathrm{TM}}+V_{\mathrm N}$ configuration in both systems. The present work retains $V_{\mathrm{TM}}$ as the isolated metal-vacancy reference and the first-neighbour $V_{\mathrm{TM}}+V_{\mathrm N}$ pair as the native vacancy-complex comparison for subsequent H incorporation. The $V_{\mathrm{TM}}+\mathrm{O}_{\mathrm N}$ configurations introduced here provide the oxygen-containing environments.

Neutral bulk defect formation energies were calculated as \cite{Zhang1991ChemicalSelf-diffusion},
\begin{equation}
E_f^{\mathrm{bulk}}(D)=E_{\mathrm{def}}^{\mathrm{bulk}}(D)-E^{\mathrm{bulk}}-\sum_i n_i\mu_i,
\label{eq:Eform}
\end{equation}
where $E_{\mathrm{def}}^{\mathrm{bulk}}(D)$ and $E^{\mathrm{bulk}}$ are the total energies of the defective and pristine bulk supercells, respectively. The quantity $n_i$ is the number of atoms of species $i$ added ($n_i>0$) or removed ($n_i<0$), and $\mu_i$ is the corresponding chemical potential. The chemical potentials were constrained by equilibrium with TiN or CrN and the relevant elemental and competing compound phases. N-rich and N-poor limits were taken from the resulting phase-stability regions. The complete chemical-potential constraints and numerical values are provided in Table~S1 of the Supporting Information.

Defect association was likewise evaluated using the same positive-for-association convention as in the preceding study. The association energy of two defects $A$ and $B$ was defined as
\begin{equation}
E_{\mathrm{assoc}}^{\mathrm{bulk}}(A,B)=E_f^{\mathrm{bulk}}(A)+E_f^{\mathrm{bulk}}(B)-E_f^{\mathrm{bulk}}(A+B).
\label{eq:Eassoc}
\end{equation}
Because the associated and separated reference states have identical overall compositions, the chemical-potential contributions cancel. The association energy can therefore be written equivalently in terms of the DFT total energies as
\begin{equation}
E_{\mathrm{assoc}}^{\mathrm{bulk}}(A,B)=E_{\mathrm{def}}^{\mathrm{bulk}}(A)+E_{\mathrm{def}}^{\mathrm{bulk}}(B)-E_{\mathrm{def}}^{\mathrm{bulk}}(A+B)-E^{\mathrm{bulk}}.
\label{eq:Eassoc_total}
\end{equation}
Positive $E_{\mathrm{assoc}}^{\mathrm{bulk}}$ denotes favourable association. This definition was applied to $V_{\mathrm{TM}}+\mathrm{O}_{\mathrm N}$ and $V_{\mathrm{TM}}+V_{\mathrm N}$, and several inequivalent nearest-neighbour separations were considered to establish the dependence of association on defect geometry. Bulk defect formation energies are provided in Table~S2 of the Supporting Information. 

Hydrogen binding was evaluated relative to two reference states: the lowest-energy interstitial H state in pristine bulk, $H_i$, which measures trapping of dissolved H, and $\frac{1}{2}H_2$, which measures incorporation from a molecular-H$_2$ reservoir. Binding relative to dissolved H in its lowest energy configuration in the pristine bulk, $H_i$, was defined as \cite{Lu2005HydrogenVacancies}
\begin{equation}
E_{\mathrm{bind}}^{H_i}(D)=E(D)+E(P+H_i)-E(D+H)-E(P),
\label{eq:EbindHi}
\end{equation}
where $P$ denotes the pristine bulk supercell. Binding relative to an external molecular-hydrogen reservoir was defined as
\cite{Cui2025NitrideVacanciesH}
\begin{equation}
E_{\mathrm{bind}}^{H_2}(D)=E(D)+\frac{1}{2}E(H_2)-E(D+H).
\label{eq:EbindH2}
\end{equation}

Positive values indicate favourable H binding relative to the selected reference state. Within a given host material, the two definitions differ by a constant energy offset and therefore give the same relative ordering of defect environments, although their absolute values describe different thermodynamic processes. A defect may trap dissolved H while further incorporation from molecular H$_2$ remains unfavourable. The molecular-H$_2$ reference describes thermodynamic uptake and does not specify the kinetic pathway of H$_2$ dissociation. Successive H addition was evaluated by adding one H atom at a time to the relaxed $n-1$ H defect environment. The incremental binding energy of the $n$th H relative to a molecular-H reservoir was defined as
\begin{equation}
E_{\mathrm{bind},n}^{H_2}=E[D+(n-1)H]+\frac{1}{2}E(H_2)-E[D+nH],
\label{eq:Ebind_seq_H2}
\end{equation}
The incremental binding energy of the $n$th H relative to the lowest energy bulk interstitial H state was evaluated as
\begin{equation}
E_{\mathrm{bind},n}^{H_i}=E[D+(n-1)H]+E(P+H_i)-E[D+nH]-E(P).
\label{eq:Ebind_seq_Hi}
\end{equation}
$E_{\mathrm{bind},n}^{H_2}$ provides a common molecular-H reference as the structures evolve from isolated atomic-H environments to configurations containing short H-H pairs. The $E_{\mathrm{bind},n}^{H_i}$ values were retained for the bulk calculations to determine the preference for each additional H to occupy the defect when H is already dissolved in the nitride.

The incremental binding energy for the surface calculations was referenced to the lowest energy H state on the pristine surface as
\begin{equation}
E_{\mathrm{bind},n}^{\mathrm{surf}}=E[D+(n-1)H]+E(S+H)-E[D+nH]-E(S),
\label{eq:Ebind_seq_surface}
\end{equation}
where $S$ denotes the pristine slab. Positive values indicate that the additional H atom is energetically more stable in the defect environment than in the pristine-surface reference state.

At each H content, several inequivalent initial H positions were relaxed, including sites near the remaining N neighbours, the $V_\mathrm{TM}$ free volume, positions opposite existing H atoms, and, where present, $\mathrm{O}_{\mathrm N}$- or $V_{\mathrm N}$-directed positions. The lowest energy
relaxed configuration identified at each H content was used to calculate the reported $E_{\mathrm{bind},n}^{H_2}$. Higher-energy configurations were retained where needed to follow competing atomic-H and H-H containing configurations. Here, an atomic-H configuration refers to a non-molecular arrangement in which H atoms occupy separate N-associated or vacancy-associated sites, without forming an H-H bonded pair. The term does not imply that the H atoms are neutral or isolated from the surrounding lattice. In the bulk, a configuration containing two hydrogen atoms in a bonded pair is described as H-H containing or as a short H-H pair, because the pair remains confined within and electronically coupled to the defect environment. At the surface, a bonded H pair that relaxes above the surface is described as molecular H$_2$. Hirshfeld populations are used to assess the degree of polarisation relative to isolated neutral H$_2$. When a higher-energy configuration was used as the starting point for the next H addition, its energy was used to track that sequence of configurations. Bulk environments were examined through six H atoms, corresponding to the sixfold first coordination shell of a metal vacancy in the B1 structure. At an L0 surface vacancy, cleavage of the (001) surface removes one nearest-neighbour N site, reducing the nitrogen coordination from six to five.

Atom-resolved charges and spin populations were analysed using the Hirshfeld partitioning scheme \cite{Hirshfeld1977Bonded-atomDensities} and were taken from the final converged geometry step of the same CP2K output used for energetic and structural analysis. Net atomic charges and spin moments are used here as relative population descriptors and are not assigned as formal oxidation states. In H-containing structures, H populations were grouped according to the relaxed H environments. The magnetic response in CrN was characterised by the maximum absolute Hirshfeld spin moment, $\max|m_{\mathrm{Cr}}|$, among Cr atoms within 3.5~\AA{} of the $V_{\mathrm{TM}}$ position. This cutoff was chosen to include the nearest Cr shell around the vacancy while excluding the next Cr shell, providing a consistent measure across the defect configurations.

The tendency for additional oxygen incorporation was examined using two substitutional $\mathrm{O}_{\mathrm N}$ atoms around the same $V_\mathrm{TM}$. Opposite-1NN and adjacent-1NN arrangements were compared with a 1NN+3NN configuration containing a more distant second oxygen atom.

Surface-O segregation relative to a bulk-like inner layer was quantified as \cite{Lvvik2005SurfaceCalculations}
\begin{equation}
E_{\mathrm{seg}}(L)=E_{\mathrm{def}}^{\mathrm{surf}}(\mathrm{O}_{\mathrm N}^{L5})-E_{\mathrm{def}}^{\mathrm{surf}}(\mathrm{O}_{\mathrm N}^{L}),
\label{eq:surface_oseg}
\end{equation}
such that positive $E_{\mathrm{seg}}$ indicates that the sampled layer $L$ is energetically preferred over the $L5$ reference.

Following the layer-matched surface-association convention used in the preceding vacancy study \cite{bhattacharjee2026nativevacancy}, surface $V_{\mathrm{TM}}$+$\mathrm{O}_{\mathrm N}$ association was referenced to isolated defects occupying the same respective layers,
\begin{equation}
E_{\mathrm{assoc}}^{\mathrm{surf}}=E_{\mathrm{def}}^{\mathrm{surf}}\left(V_{\mathrm{TM}}^{L_{\mathrm{TM}}}\right)+
E_{\mathrm{def}}^{\mathrm{surf}}\left(\mathrm{O}_{\mathrm N}^{L_O}\right)-E_{\mathrm{def}}^{\mathrm{surf}}\left(V_{\mathrm{TM}}^{L_{\mathrm{TM}}}+\mathrm{O}_{\mathrm N}^{L_O}\right)-E^{\mathrm{surf}}.
\label{eq:EassocSurf}
\end{equation}
Here, $E^{\mathrm{surf}}$ is the energy of the pristine slab. The isolated $\mathrm{O}_{\mathrm N}$ reference was taken at the same depth $L_O$ as in the complex. This separates $V_{\mathrm{TM}}$+$\mathrm{O}_{\mathrm N}$ association from the independent tendency of oxygen to segregate towards the surface. Hydrogen binding on pristine and defective surfaces was evaluated relative to molecular H$_2$ using the same positive-binding convention as Eq.~\ref{eq:EbindH2}. Several inequivalent H configurations were relaxed for the selected $V_{\mathrm{TM}}+\mathrm{O}_{\mathrm N}$ surface complexes, with additional structural and energetic comparisons provided in the Supporting Information.

To distinguish the energetic cost of deforming the vacancy environment from the H-host interaction, the lowest energy $V_{\mathrm{Ti}}+H$ and $V_{\mathrm{Cr}}+H$ configurations were analysed by evaluating the host geometry adopted in the presence of H. Specifically, H was removed from the fully relaxed $V_{\mathrm{TM}}+H$ structure while the remaining atoms were retained at their H-relaxed positions. The resulting H-free configuration is denoted $V_{\mathrm{TM}}^{*}$. The energetic cost of host deformation and the favourable H-host interaction were then evaluated as
\begin{align}
E_{\mathrm{def}}^{\mathrm{host}}&=E(V_{\mathrm{TM}}^{*})-E(V_{\mathrm{TM}}),\\E_{\mathrm{int}}^{H}&=E(V_{\mathrm{TM}}^{*})+ \frac{1}{2}E(H_2)-E(V_{\mathrm{TM}}+H),
\end{align}
respectively. With this convention, positive $E_{\mathrm{def}}^{\mathrm{host}}$ represents an energetic cost, whereas positive $E_{\mathrm{int}}^{H}$ represents a favourable H-host interaction. Accordingly,
\begin{equation}
E_{\mathrm{bind}}^{H_2}=E_{\mathrm{int}}^{H}-E_{\mathrm{def}}^{\mathrm{host}}.
\label{eq:H_binding_decomposition}
\end{equation}

Selected relaxed bulk structures were further analysed using atom- and angular momentum resolved projected densities of states (PDOS). Projections included H $1s$, O $2p$, neighbouring N $2p$, and metal $d$ states, with equivalent environments used for direct defect comparisons. The PDOS was broadened using normalised Gaussian functions with $\sigma=0.10$~eV on a 0.02~eV energy grid and referenced to the Fermi level.

\section{Results}

\label{sec:results}

\subsection{Bulk defect association and hydrogen binding}
\label{sec:bulk}

We first establish the preferred bulk defect associations and examine how oxygen affects single-H binding. We then consider further oxygen incorporation and successive H addition, including the formation of H$_2$ molecules at higher H contents. Finally, we analyse structural, energetic, electronic, and magnetic responses to understand the contrasting H-binding behaviour of TiN and CrN.

\subsubsection{Association of $\mathrm{O}_{\mathrm N}$ and $V_{\mathrm N}$ with $V_{\mathrm{TM}}$}
\label{sec:bulk_association}
\begin{figure}[h]
    \centering\includegraphics[width=0.8\linewidth]{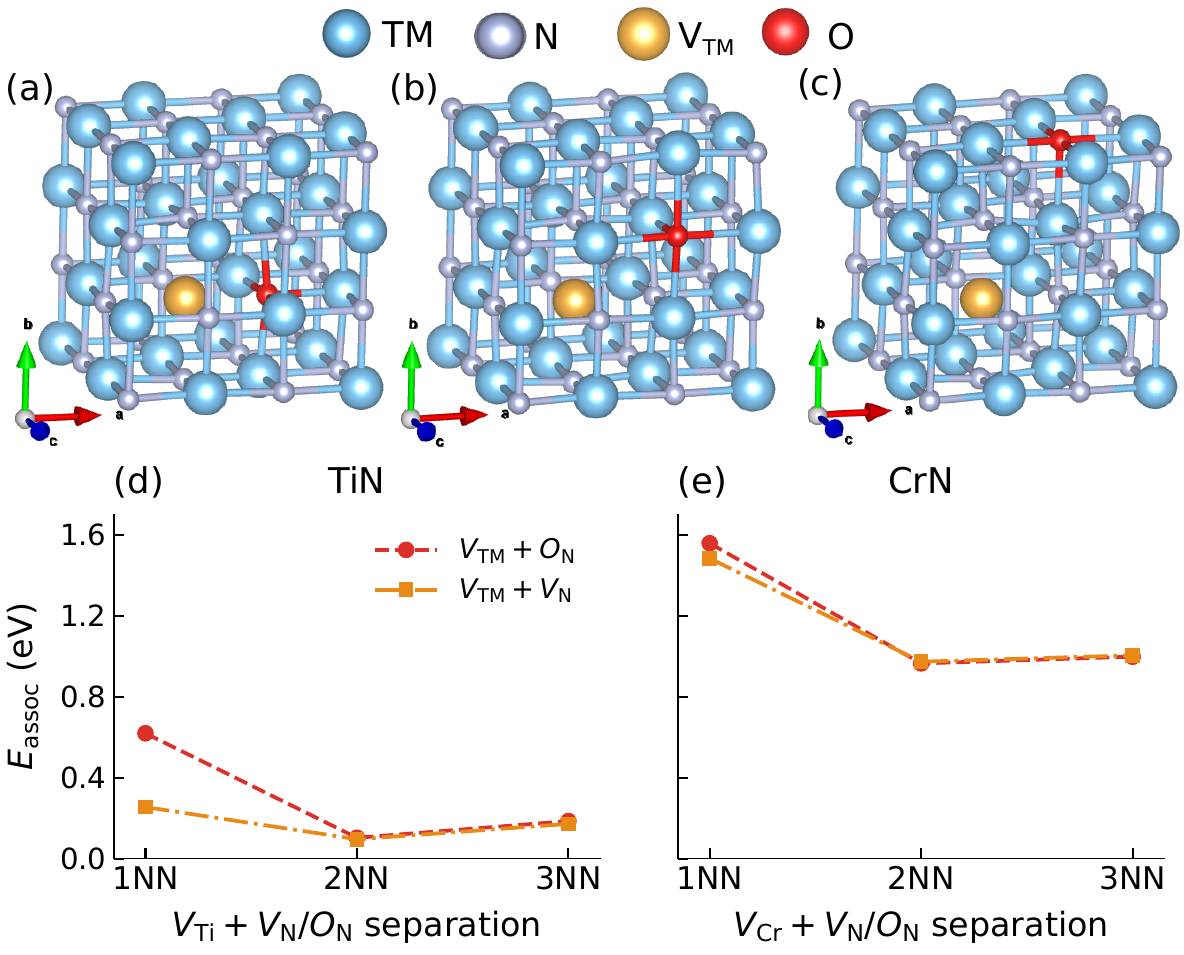}
    \caption{Bulk association of $\mathrm{O}_{\mathrm N}$ and $V_{\mathrm N}$ with $V_{\mathrm {TM}}$ in TiN and CrN. Illustrative relaxed $V_{\mathrm{TM}}+\mathrm{O}_{\mathrm N}$ configurations for (a) 1NN, (b) 2NN, and (c) 3NN nitrogen-sublattice sites relative to $V_{\mathrm{TM}}$. The structures in (a-c) are cropped from the simulation cells. Association energies of $\mathrm{O}_{\mathrm N}$ and $V_{\mathrm N}$ with (d) $V_{\mathrm{Ti}}$ in TiN and (e) $V_{\mathrm{Cr}}$ in CrN as a function of neighbour shell.}
    \label{fig:bulk_association}
\end{figure}

The association energies of the substitutional oxygen and native nitrogen vacancies with the metal vacancies are shown in Figure~\ref{fig:bulk_association}. The 1NN configuration shows the strongest association among the three separations considered in both TiN and CrN. In TiN, $E_{\mathrm{assoc}}$ for $V_{\mathrm{Ti}}+\mathrm{O}_{\mathrm N}$ is 0.619~eV at 1NN, compared with 0.103 and 0.185~eV at 2NN and 3NN, respectively. The $V_{\mathrm{Ti}}+V_{\mathrm N}$ values were 0.251, 0.094, and 0.170~eV. The principal distinction in TiN is the additional short-range stabilisation of the 1NN oxygen-containing complex, whereas the two defect pairs have similar association energies at larger separations.

The association was markedly stronger for CrN, where the $V_{\mathrm{Cr}}+\mathrm{O}_{\mathrm N}$ association energies are 1.558, 0.964, and 0.997~eV at 1NN, 2NN, and 3NN, respectively, while $V_{\mathrm{Cr}}+V_{\mathrm N}$ are 1.483, 0.972, and 1.057~eV, respectively. The similar values indicate that both $\mathrm{O}_{\mathrm N}$ and $V_{\mathrm N}$ remain associated with $V_{\mathrm{Cr}}$ over the separations considered. The lowest energy 1NN $V_{\mathrm{TM}}+\mathrm{O}_{\mathrm N}$ complexes were used for the subsequent H-binding calculations.

\clearpage

\subsubsection{Single H binding at $V_{\mathrm{TM}}$, $V_{\mathrm{TM}}+\mathrm{O}_{\mathrm N}$, and $V_{\mathrm{TM}}+V_{\mathrm N}$}

\label{sec:bulk_single_H}
\begin{figure}[ht]

    \centering
    \includegraphics[width=0.8\linewidth]{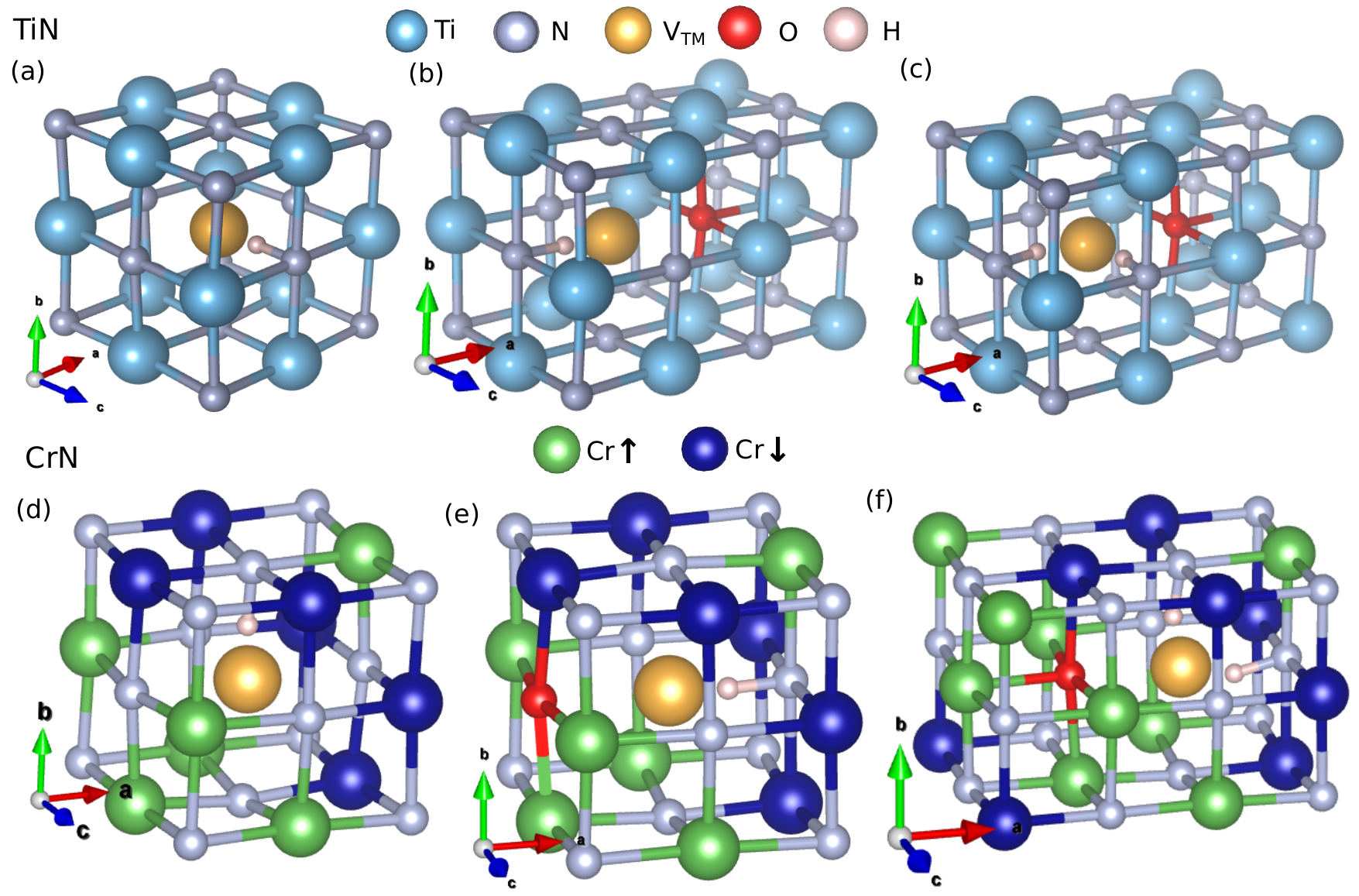}
    \caption{Relaxed H configurations in bulk TiN (a-c) and CrN (d-f). Panels (a,d) show $V_{\mathrm{TM}}$ with a single H atom, (b,e) show $V_{\mathrm{TM}}+\mathrm{O}_{\mathrm N}$ with a single H atom, and (c,f) show $V_{\mathrm{TM}}+\mathrm{O}_{\mathrm N}$ with two H atoms. Atomistic views are cropped from the simulation cells for clarity.}
    \label{fig:bulk_secondH}
\end{figure}

Single H binding energies for $V_{\mathrm{TM}}$, $V_{\mathrm{TM}}+\mathrm{O}_{\mathrm N}$, and $V_{\mathrm{TM}}+V_{\mathrm N}$ are summarised in Table~\ref{tab:bulk_firstH} and illustrated in Figure~\ref{fig:bulk_secondH} (a), (b) for TiN and (d), (e) for CrN. Using the $H_i$ reference ($E_{\mathrm{bind}}^{H_i}$), incorporation of $\mathrm{O}_{\mathrm N}$ changes the value from 1.991 to 1.977~eV in TiN, corresponding to $\Delta E_{\mathrm{bind}}=-0.014$~eV relative to $V_{\mathrm{TM}}$. In CrN, the change is from
3.165 to 3.180~eV, or $\Delta E_{\mathrm{bind}}=+0.015$~eV.
Despite the strong $V_{\mathrm{TM}}+\mathrm{O}_{\mathrm N}$ association established in Section~\ref{sec:bulk_association}, substitutional oxygen has only a small effect on the binding of a single H atom in the bulk.

The $E_{\mathrm{bind}}^{H_2}$ values show the same relative ordering. In TiN, $E_{\mathrm{bind}}^{H_2}$ is $-0.297$~eV for $V_{\mathrm{Ti}}$ and $-0.310$~eV for $V_{\mathrm{Ti}}+\mathrm{O}_{\mathrm N}$, while the CrN values are $+1.180$ and $+1.195$~eV. At $V_{\mathrm{Ti}}+V_{\mathrm N}$, $E_{\mathrm{bind}}^{H_2}$ increases to $+0.651$~eV, 0.947~eV above the $V_{\mathrm{Ti}}$ value. The $V_{\mathrm{Cr}}+V_{\mathrm N}$ value is $+1.096$~eV, 0.085~eV below $V_{\mathrm{Cr}}$, giving a more pronounced material dependent effect of $V_{\mathrm N}$. A neighbouring $V_{\mathrm N}$ enhances single H binding in TiN but slightly weakens it in CrN.

Within the $V_{\mathrm{TM}}+\mathrm{O}_{\mathrm N}$ complexes, the lowest energy H configurations were found to be N-H-like, with minimum N-H distances of 1.038~\AA{} in TiN and 1.039~\AA{} in CrN. These distances are approximately 0.03~\AA{} longer than the experimental N-H bond length of 1.012~\AA{} in solid ammonia, supporting their description as N-H-like configurations \cite{Fortes2003HydrogenCalculations}. The nearest H-O distances remain much larger, at 3.268~\AA{} in TiN and 3.172~\AA{} in CrN. Among the O-directed configurations sampled, the lowest O-H-like states were approximately 0.685 eV above the TiN minimum and 1.238 eV above the CrN minimum. The O-H-like structures and additional single H configurations are given in Table~S3 and Figure~S1 of the Supporting Information.  These results identify neighbouring N sites as the preferred single H binding sites in the $V_{\mathrm{TM}}+\mathrm{O}_{\mathrm N}$ complexes.

\begin{table}[htpb]

   \centering
   \caption{Single H binding energies for $V_{\mathrm{TM}}$, $V_{\mathrm{TM}}+\mathrm{O}_{\mathrm N}$, and $V_{\mathrm{TM}}+V_{\mathrm N}$ in bulk TiN and CrN. $\Delta E_{\mathrm{bind}}$ is the change in $E_{\mathrm{bind}}^{H_i}$ relative to $V_{\mathrm{TM}}$. All energies are in eV.}
    \label{tab:bulk_firstH}
    \small
    \begin{tabular}{llrrr}
        \toprule
        Material & Defect environment & $E_{\mathrm{bind}}^{H_i}$ & $E_{\mathrm{bind}}^{H_2}$ & $\Delta E_{\mathrm{bind}}$ \\
        \midrule
        TiN & $V_{\mathrm{Ti}}$ & 1.991 & -0.297 & - \\
            & $V_{\mathrm{Ti}}+\mathrm{O}_{\mathrm N}$ (1NN) & 1.977 & -0.310 & -0.014 \\
            & $V_{\mathrm{Ti}}+V_{\mathrm N}$ (1NN) & 2.938 &  0.651 &  0.947 \\
        \addlinespace
        CrN & $V_{\mathrm{Cr}}$ & 3.165 & 1.180 & - \\
            & $V_{\mathrm{Cr}}+\mathrm{O}_{\mathrm N}$ (1NN) & 3.180 & 1.195 &  0.015 \\
            & $V_{\mathrm{Cr}}+V_{\mathrm N}$ (1NN) & 3.080 & 1.096 & -0.085 \\
        \bottomrule
    \end{tabular}
\end{table}

\FloatBarrier

\subsubsection{Two-oxygen coordination around bulk metal vacancies}
\label{sec:bulk_oxygen_coordination}

Among the two-O arrangements considered, the opposite-1NN configuration has the lowest energy in both materials. The adjacent-1NN structure lies only 0.087~eV higher in TiN and 0.031~eV higher in CrN. Positioning the second oxygen at 3NN increases the energy by 0.627~eV in TiN and 0.688~eV in CrN. Thus, within the two-O configurations considered, arrangements with both oxygen atoms in the first-neighbour shell are preferred over the 1NN+3NN arrangement. This comparison establishes the relative preference among the two-O geometries. Oxygen displacements remain minor ($\lesssim 0.13$~\AA), so the three motifs remain structurally distinct after relaxation. The relative energies are summarised in Table~\ref{tab:bulk_secondO}. The sampled arrangements are illustrated in Figure~S2, and their relaxed O-vacancy distances and oxygen displacements are reported in Table~S4 of the Supporting Information.

\begin{table}[htpb]
    \centering
    \caption{Relative energies of $V_{\mathrm{TM}}+2\mathrm{O}_{\mathrm N}$ arrangements in bulk TiN and CrN. Energies are referenced to the opposite-1NN minimum in each material. The second-O shell specifies the coordination shell of the second $\mathrm{O}_{\mathrm N}$ relative to $V_{\mathrm{TM}}$.}
    \label{tab:bulk_secondO}
    \small
    \begin{tabular}{llcr}
        \toprule
        Material & Arrangement & Second-O shell & $\Delta E$ (eV) \\
        \midrule
        TiN & opposite-1NN & 1 & 0.000 \\
            & adjacent-1NN   & 1 & 0.087 \\
            & 1NN+3NN   & 3 & 0.627 \\
        \addlinespace
        CrN & opposite-1NN & 1 & 0.000 \\
            & adjacent-1NN   & 1 & 0.031 \\
            & 1NN+3NN   & 3 & 0.688 \\
        \bottomrule
    \end{tabular}
\end{table}
\FloatBarrier

\subsubsection{Sequential H incorporation at bulk vacancy complexes}
\label{sec:bulk_sequential_H}

\begin{figure}[htbp]
    \centering
    \includegraphics[width=\textwidth]{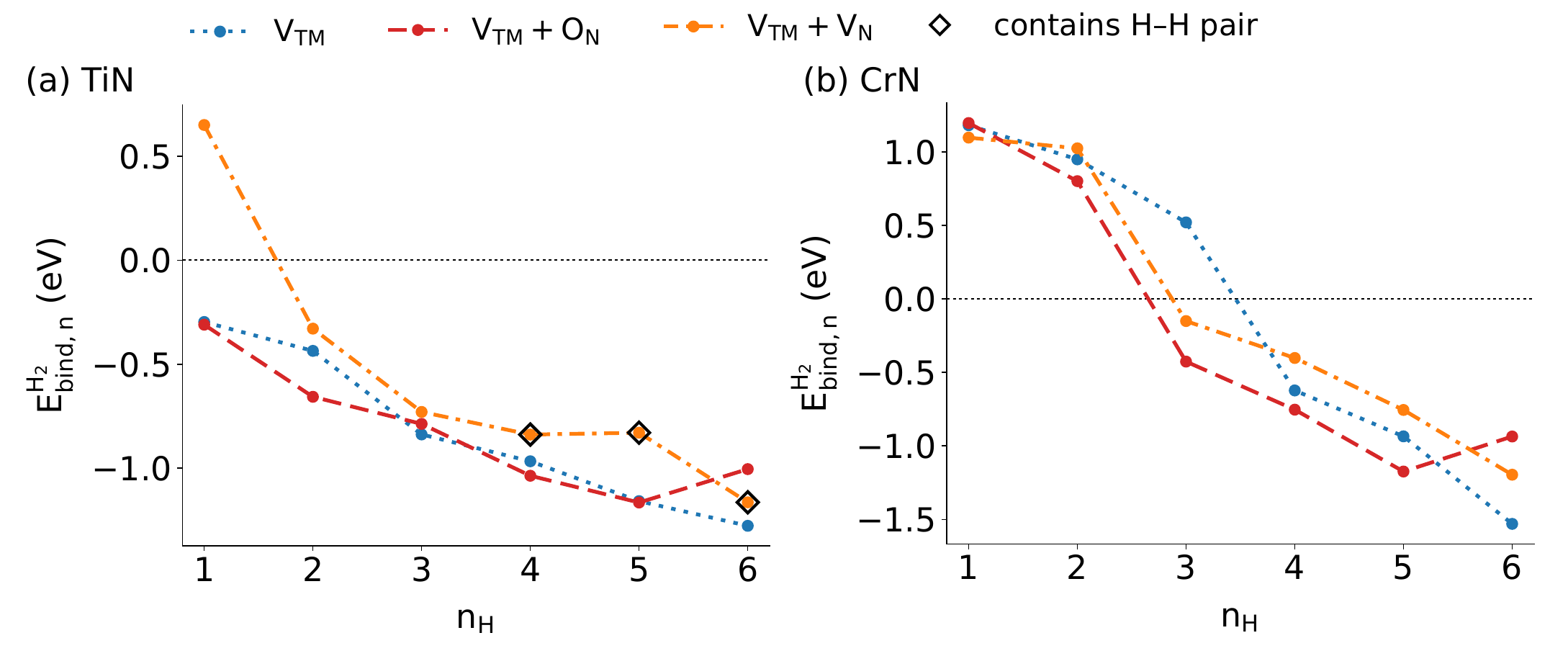}
    \caption{Incremental H binding during successive H addition to bulk vacancy environments in (a) TiN and (b) CrN. $E_{\mathrm{bind},n}^{H_2}$ is the binding energy of the $n$th H atom relative to $\frac{1}{2}E(\mathrm{H}_2)$. The horizontal line at zero separates favourable and unfavourable successive H incorporation, with positive values indicating that addition of the next H atom is thermodynamically favourable relative to the molecular-H$_2$ reference. Diamond symbols in (a) mark the structures of TiN $V_{\mathrm{Ti}}+V_{\mathrm N}$ containing a short H-H pair, found at four, five, and six H atoms. No corresponding H-H containing configuration is identified for any CrN vacancy environment up to six H atoms.}
    \label{fig:bulk_sequential_H}
\end{figure}

Starting from the lowest energy single H configuration, additional H atoms were introduced one at a time into each of the $V_{\mathrm{TM}}$, $V_{\mathrm{TM}}+\mathrm{O}_{\mathrm N}$, and $V_{\mathrm{TM}}+V_{\mathrm N}$ environments. The resulting incremental binding energies are shown in Figure~\ref{fig:bulk_sequential_H}, and the configurations and both H-reference energies are listed in Table~S12 of the Supporting Information.

The binding energy of the second H atom relative to $\frac{1}{2}H_2$, denoted as $E_{\mathrm{bind},2}^{H_2}$ has values of 0.948~eV for $V_{\mathrm{Cr}}$, 0.800~eV for $V_{\mathrm{Cr}}+\mathrm{O}_{\mathrm N}$, and 1.023~eV for $V_{\mathrm{Cr}}+V_{\mathrm N}$, indicating favourable incorporation of the second H atom in all three cases. Conversely, the respective TiN values are $-0.436$, $-0.657$, and $-0.329$~eV, indicating that such 
incorporation is unfavourable in all three environments. When referenced instead to H at its lowest energy bulk interstitial site, $E_{\mathrm{bind},2}^{H_i}$ is positive in all environments 
for both materials, ranging from 1.631 to 1.959~eV in TiN and from 2.785 to 3.008~eV in CrN. This implies that the presence of $\mathrm{O}_{\mathrm N}$ lowers $E_{\mathrm{bind},2}^{H_2}$ in both materials, making the incorporation of the second H atom less favourable. However, the influence of $\mathrm{O}_{\mathrm N}$ on H binding is not necessarily monotonic with respect to addition of more H atoms, as discussed in the following sections. The first- and second-H binding energies are summarised in Table~\ref{tab:bulk_secondH}.

\begin{table}[htbp]
    \centering
    \caption{Binding energies for the first and second H atoms in bulk TiN and CrN vacancy environments.
    $E_{\mathrm{bind},n}^{H_2}$ and $E_{\mathrm{bind},n}^{H_i}$ follow the definitions given in
    Eqs.~\ref{eq:Ebind_seq_H2} and \ref{eq:Ebind_seq_Hi}, respectively.
    $\Delta E_{\mathrm{bind}}=E_{\mathrm{bind},2}^{H_2}-E_{\mathrm{bind},1}^{H_2}$,
    with negative values indicating that the second H atom is less favourably bound than the first. The final column lists the local environments of the two H atoms in the lowest-energy configuration. All energies are in eV.}
    \label{tab:bulk_secondH}

    \small
    \setlength{\tabcolsep}{5pt}
    \renewcommand{\arraystretch}{1.2}

    \begin{tabularx}{\linewidth}{@{}llrrrr>{\raggedright\arraybackslash}X@{}}
        \toprule
        Material & Defect environment &
        $E_{\mathrm{bind},1}^{H_2}$ &
        $E_{\mathrm{bind},2}^{H_2}$ &
        $E_{\mathrm{bind},2}^{H_i}$ &
        $\Delta E_{\mathrm{bind}}$ &
        \shortstack[l]{Local H environments in\\lowest-energy configuration} \\
        \midrule
        TiN & $V_{\mathrm{Ti}}$
            & -0.297 & -0.436 & 1.851 & -0.139
            & N-H-like, N-H-like \\
            & \shortstack[l]{$V_{\mathrm{Ti}}+\mathrm{O}_{\mathrm N}$ (1NN)}
            & -0.310 & -0.657 & 1.631 & -0.347
            & N-H-like, N-H-like \\
            & \shortstack[l]{$V_{\mathrm{Ti}}+V_{\mathrm N}$ (1NN)}
            & 0.651 & -0.329 & 1.959 & -0.980
            & N-H-like, vacancy-associated \\
        \addlinespace
        CrN & $V_{\mathrm{Cr}}$
            & 1.180 & 0.948 & 2.932 & -0.232
            & N-H-like, N-H-like \\
            & \shortstack[l]{$V_{\mathrm{Cr}}+\mathrm{O}_{\mathrm N}$ (1NN)}
            & 1.195 & 0.800 & 2.785 & -0.395
            & N-H-like, N-H-like \\
            & \shortstack[l]{$V_{\mathrm{Cr}}+V_{\mathrm N}$ (1NN)}
            & 1.096 & 1.023 & 3.008 & -0.073
            & N-H-like, vacancy-associated \\
        \bottomrule
    \end{tabularx}
\end{table}

The most stable two H configurations at $V_{\mathrm{TM}}$ and $V_{\mathrm{TM}}+\mathrm{O}_{\mathrm N}$ in both materials contain two separate N-H environments, with distances of 1.03 - 1.04~\AA{}. In the $V_{\mathrm{TM}}+\mathrm{O}_{\mathrm N}$ configurations, the nearest O-H distances are 2.24 and 3.24~\AA{} in CrN and 2.30 and 3.29~\AA{} in TiN, respectively. O-directed configurations were also sampled explicitly, with the lowest energy configurations lying 1.147~eV above the CrN minimum and 0.508~eV above the TiN minimum. The $V_{\mathrm{TM}}+V_{\mathrm N}$ configurations contain one N-H-like H atom and a second H atom associated with the nitrogen-vacancy environment. The recurrence of this vacancy-centred configuration is qualitatively consistent with our earlier study, in which a $H_{\mathrm N}$ configuration was obtained as a defect state \cite{Bhattacharjee2025ElucidatingNitride}.

At higher H contents, from three through six H atoms, the two H references distinguish incorporation from a molecular-H$_2$ reservoir from binding of H already dissolved in the nitride. As shown in Figure~\ref{fig:bulk_sequential_H}, $E_{\mathrm{bind},n}^{H_2}$ is negative for all three TiN environments from the third through sixth H atoms. In CrN, incorporation of the third H atom is favourable relative to $\frac{1}{2}H_2$ only at $V_{\mathrm{Cr}}$, where $E_{\mathrm{bind},3}^{H_2}=+0.519$~eV. The subsequent additions at $V_{\mathrm{Cr}}$, and addition of the third through sixth H atoms at $V_{\mathrm{Cr}}+\mathrm{O}_{\mathrm N}$ and $V_{\mathrm{Cr}}+V_{\mathrm N}$, are unfavourable relative to the molecular-H$_2$ reference. Hence, at the highest H content considered, incorporation of the sixth H atom from the molecular reservoir is unfavourable in all six bulk environments.

The influence of $\mathrm{O}_{\mathrm N}$ on successive H binding depends on the H content. Although $\mathrm{O}_{\mathrm N}$ weakens binding of the second H atom relative to $V_{\mathrm{TM}}$ in both materials, the difference in binding energy varies in magnitude and changes sign for some subsequent H additions, as shown in Figure~\ref{fig:bulk_sequential_H}. $E_{\mathrm{bind},6}^{H_i}$ remains positive in all six environments, with values of 1.009, 1.282, and 1.122~eV for the three TiN environments and 0.455, 1.049, and 0.789~eV for CrN. Thus, H binding relative to the bulk interstitial reference remains favourable even when further incorporation from the molecular-H$_2$ reservoir is unfavourable. The defect structure may therefore influence the amount and local distribution of retained H within the coating.

\begin{figure}[h]
    \centering
    \includegraphics[width=0.7\linewidth]{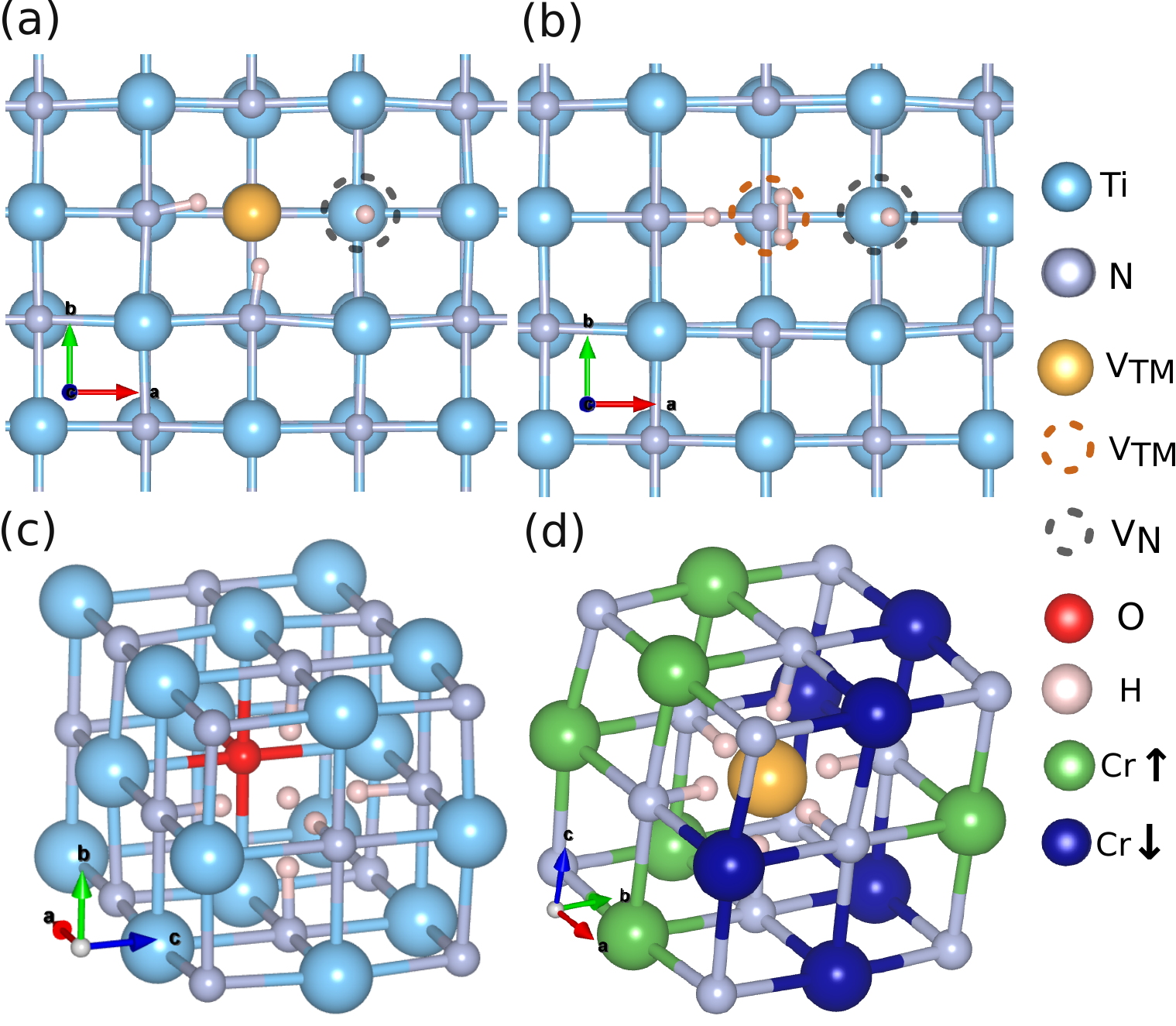}
    \caption{Relaxed bulk configurations illustrating the onset and absence of H-H pair formation during successive H addition. (a) TiN $V_{\mathrm{Ti}}+V_{\mathrm N}$ with three H atoms, with all H atoms remaining in localised atomic-H environments. (b) The configuration consisting of four hydrogen atoms, where the lowest energy sampled state contains a short H-H pair with $d_{\mathrm{H-H}}\approx0.748$~\AA{}. (c) TiN $V_{\mathrm{Ti}}+O_{\mathrm N}$ with six H atoms, with no short H-H pair. (d) CrN $V_{\mathrm{Cr}}$ with six H atoms, with all H atoms remaining atomic. The comparison shows that H-H formation in the bulk depends on the defect environment and, over the H contents examined, occurs only at $V_{\mathrm{Ti}}+V_{\mathrm N}$. Atomistic views are cropped from the simulation cells for clarity.}
    \label{fig:bulk_HH_structures}
\end{figure}

The structures obtained with increasing H content show that the energetic trend in Figure~\ref{fig:bulk_sequential_H} does not directly determine whether the H atoms remain atomic or form a short H-H pair. $V_{\mathrm{Ti}}$ and $V_{\mathrm{Ti}}+\mathrm{O}_{\mathrm N}$ retain localised atomic H through six H atoms, and the same behaviour is found for all three $V_{\mathrm{Cr}}$ environments. Bulk $V_{\mathrm{Ti}}+V_{\mathrm N}$ behaves differently, as illustrated in Figure~\ref{fig:bulk_HH_structures}. With three H atoms, all H atoms remain in atomic-H environments, whereas at four H atoms the lowest energy sampled configuration contains a short H-H pair with $d_{\mathrm{H-H}}\approx0.748$~\AA{}. The most stable fully atomic four H configuration lies only 0.033~eV higher. Starting from either the atomic or H-H containing four H configuration, addition of the fifth H atom leads to the same final structure with an H-H pair, with the two final states differing in energy by 0.001~eV. The lowest energy configurations containing five and six H atoms also contain a short H-H pair. Short H-H pair formation in the bulk is therefore dependent on the defect environment and should not be interpreted as evidence for favourable continued incorporation, since the incremental $E_{\mathrm{bind},n}^{H_2}$ values for $V_{\mathrm{Ti}}+V_{\mathrm N}$ are already negative. The energy differences between the competing atomic-H and H-H containing configurations are given in Table~S14 of the Supporting Information.

The Hirshfeld populations also distinguish the H-H containing configurations from the localised atomic-H states. At four, five, and six H atoms in $V_{\mathrm{Ti}}+V_{\mathrm N}$, the H atoms forming the short H-H pair have mean net charges of $+0.386$, $+0.381$, and $+0.370\,e$, respectively, while the coexisting N-H- and $V_{\mathrm N}$-associated H atoms remain at approximately $+0.53$-$+0.57\,e$. The H-H pair is electronically distinct from the localised atomic-H environments but is polarised by the surrounding defect and is therefore not equivalent to an isolated neutral
H$_2$ molecule. $\mathrm{O}_{\mathrm N}$ also responds electronically as the H content increases despite remaining outside the preferred direct H coordination. Its Hirshfeld net charge changes from $+0.493$ to $+0.377\,e$ in CrN and from $+0.470$ to $+0.373\,e$ in TiN between the H free and six H configurations. These changes are non-monotonic and are treated as population redistribution, not as formal changes in oxidation state (Tables~S15 and S17 of the Supporting Information).

The magnetic response in CrN can be compared with pristine bulk CrN, where the maximum absolute Hirshfeld spin moment on Cr is $2.830\,\mu_{\mathrm B}$ and the Hirshfeld Cr net charge is approximately $-0.785\,e$. At the H-free defects, $\max|m_{\mathrm{Cr}}|$ is $2.823\,\mu_{\mathrm B}$ for $V_{\mathrm{Cr}}$, $2.847\,\mu_{\mathrm B}$ for $V_{\mathrm{Cr}}+\mathrm{O}_{\mathrm N}$, and $3.004\,\mu_{\mathrm B}$ for $V_{\mathrm{Cr}}+V_{\mathrm N}$. The first two values remain close to the pristine bulk value, while the mixed vacancy complex produces a minimal increase before H incorporation. The local Cr response changes only weakly with H content at $V_{\mathrm{Cr}}$ and $V_{\mathrm{Cr}}+\mathrm{O}_{\mathrm N}$, where $\max|m_{\mathrm{Cr}}|$ lies within approximately 2.82-2.91~$\mu_{\mathrm B}$ through six H atoms.

In the case of $V_{\mathrm{Cr}}+V_{\mathrm N}$, however, $\max|m_{\mathrm{Cr}}|$ is $2.869\,\mu_{\mathrm B}$ with three H atoms but increases to $3.548\,\mu_{\mathrm B}$ with four H atoms and remains close to $3.5\,\mu_{\mathrm B}$ through six H atoms. This identifies a pronounced change in the maximum local Cr spin population for the sampled $V_{\mathrm{Cr}}+V_{\mathrm N}$ complex. The maximum moment alone does not establish whether the response is distributed across several Cr atoms or quantify the change in the summed local moments. For comparison, neutron-diffraction measurements report an ordered Cr moment of approximately $2.4\,\mu_{\mathrm B}$ for antiferromagnetic CrN \cite{Corliss1960AntiferromagneticCrN}. This experimental ordered moment is not directly equivalent to a Hirshfeld-partitioned spin population, so the calculated values are interpreted primarily through their relative changes within the same computational framework. The calculations use neutral supercells, and Hirshfeld net charges are population-analysis descriptors rather than formal oxidation states. The maximum absolute local Cr spin moments are provided in Table~S16 of the Supporting Information.

\subsubsection{Energetic and electronic origin of the TiN-CrN hydrogen uptake behaviour}
\label{sec:bulk_H_origin}

The preceding results show that H binds more favourably at $V_{\mathrm{Cr}}$ in CrN than at $V_{\mathrm{Ti}}$ in TiN. To identify the origin of this difference for a single H atom, the binding energy at $V_{\mathrm{Ti}}$ and $V_{\mathrm{Cr}}$ was separated into the favourable H-host interaction and the energetic cost of deforming the vacancy environment, as defined in Section~\ref{sec:methods}. This decomposition distinguishes whether the stronger H binding in CrN arises primarily because the vacancy environment can accommodate H with a smaller deformation cost or because H interacts more favourably with the surrounding host.

\begin{figure}[h]
\centering
\includegraphics[width=\linewidth]{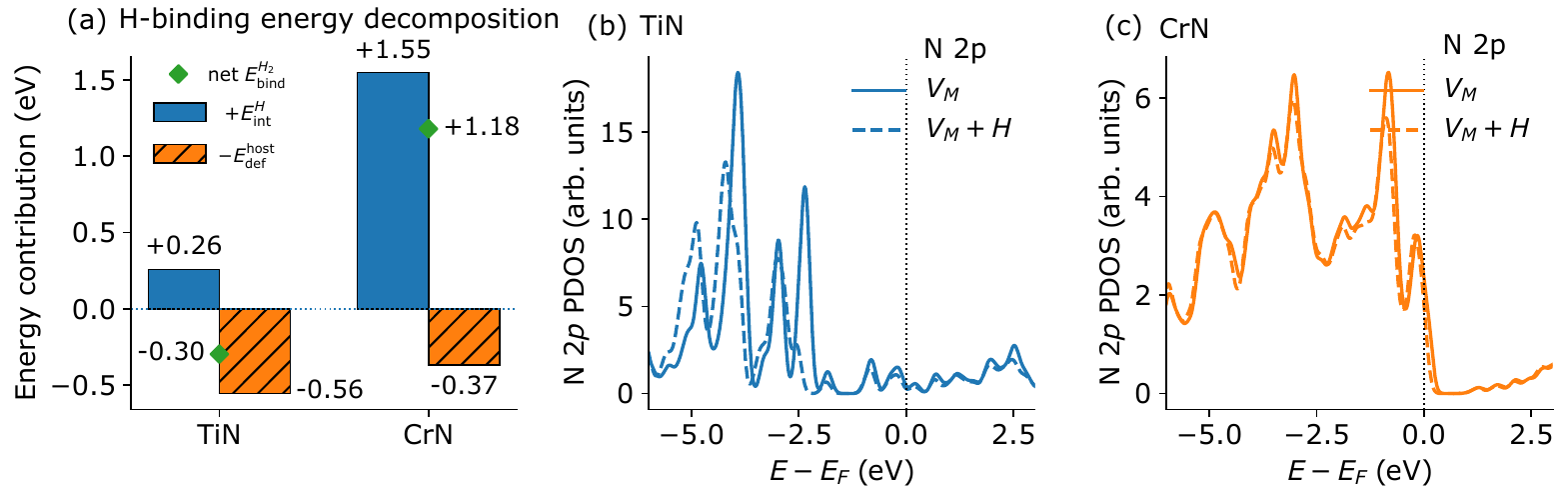}
\caption{Energetic and electronic origin of the bulk TiN-CrN single H binding contrast. (a) Decomposition of the H binding energy at $V_{\mathrm{TM}}$ into the favourable H-host interaction, $E_{\mathrm{int}}^{H}$, and the opposing host deformation contribution, $-E_{\mathrm{def}}^{\mathrm{host}}$; diamonds denote the resulting net $E_{\mathrm{bind}}^{H_2}$. (b,c) N~$2p$ PDOS of the same neighbouring N atoms before and after H incorporation at $V_{\mathrm{Ti}}$ and $V_{\mathrm{Cr}}$, respectively, with energies referenced to the Fermi level. The stronger H binding at $V_{\mathrm{Cr}}$ arises predominantly from the more favourable H-host interaction and the smaller deformation cost. The neighbouring N-derived states undergo a smaller H-induced redistribution.}
\label{fig:bulk_H_mechanism}
\end{figure}

At $V_{\mathrm{Ti}}$, the H-host interaction, $E_{\mathrm{int}}^{H}$, is 0.259~eV and the host-deformation cost, $E_{\mathrm{def}}^{\mathrm{host}}$, is 0.555~eV. The deformation cost therefore exceeds the favourable interaction, giving a binding energy relative to $\frac{1}{2}H_2$, $E_{\mathrm{bind}}^{H_2}$, of $-0.297$~eV. At $V_{\mathrm{Cr}}$, $E_{\mathrm{int}}^{H}$ increases to 1.550~eV, while $E_{\mathrm{def}}^{\mathrm{host}}$ decreases to 0.370~eV, resulting in $E_{\mathrm{bind}}^{H_2}=+1.180$~eV. The approximately 1.48~eV difference in H binding between $V_{\mathrm{Cr}}$ and $V_{\mathrm{Ti}}$ is therefore dominated by the H-host interaction as about 1.29~eV arises from the stronger interaction in CrN, compared with only about 0.19~eV from its lower deformation cost. The corresponding energetic decomposition is shown in Figure~\ref{fig:bulk_H_mechanism}(a).

The projected density of states (PDOS) provides a complementary view of this response. The N 2p states of the same neighbouring N atoms were compared before and after H incorporation at $V_{\mathrm{Ti}}$ and $V_{\mathrm{Cr}}$ (Figure~\ref{fig:bulk_H_mechanism} b,c). In TiN, H incorporation produces a pronounced redistribution of the neighbouring N 2p states, whereas the same states in CrN exhibit smaller changes. Variations in the metal-$d$ states around $V_{\mathrm{Cr}}$ are also relatively minor. These electronic changes are consistent with the energetic decomposition as the $V_{\mathrm{Cr}}$ environment provides more favourable interaction with H, without the larger structural and electronic reorganisation observed around $V_{\mathrm{Ti}}$. The PDOS supports the different electronic responses of the two vacancy environments, whereas the energetic decomposition directly quantifies the origin of the binding-energy difference.

The PDOS also supports an indirect role for $\mathrm{O}_{\mathrm N}$ in bulk single-H binding. In the $V_{\mathrm{TM}}+\mathrm{O}_{\mathrm N}$ complexes, the H-related states remain broadly similar to those at $V_{\mathrm{TM}}$, while the O $2p$ states are only weakly perturbed by H incorporation. This agrees with the N-H-like minimum-energy structures, in which $\mathrm{O}_{\mathrm N}$ remains outside the preferred direct H coordination despite stabilising the vacancy complex. The H $1s$, O $2p$, and metal-$d$ spectra are provided in Figure~S4 of the Supporting Information. 




\subsection{Surface segregation and geometry-dependent hydrogen affinity}

\label{sec:surface_oh}

At the (001) surface, the bulk behaviour is modified by the coupling between oxygen segregation, $V_\mathrm{TM}$ depth, and the geometry of the vacancy environment. The loss of translational symmetry also introduces distinct orientations for otherwise equivalent bulk defect separations, making the H affinity sensitive to both defect depth and surrounding configuration. The geometry-dependent survey first considers one H atom at near-surface $V_{\mathrm{TM}}+\mathrm{O}_{\mathrm N}$ complexes. Starting from the lowest energy single H configuration, additional H atoms are introduced sequentially into the surface $L0$ $V_{\mathrm{TM}}$, $V_{\mathrm{TM}}+\mathrm{O}_{\mathrm N}$, and $V_{\mathrm{TM}}+V_{\mathrm N}$ environments to examine how H binding and the preferred configuration evolve with increasing H content. 

\subsubsection{Competition between oxygen segregation and $V_{\mathrm{TM}}$+$\mathrm{O}_{\mathrm N}$ association}

\label{sec:surface_segregation_association}

\begin{figure}[htbp]

    \centering\includegraphics[width=\linewidth]{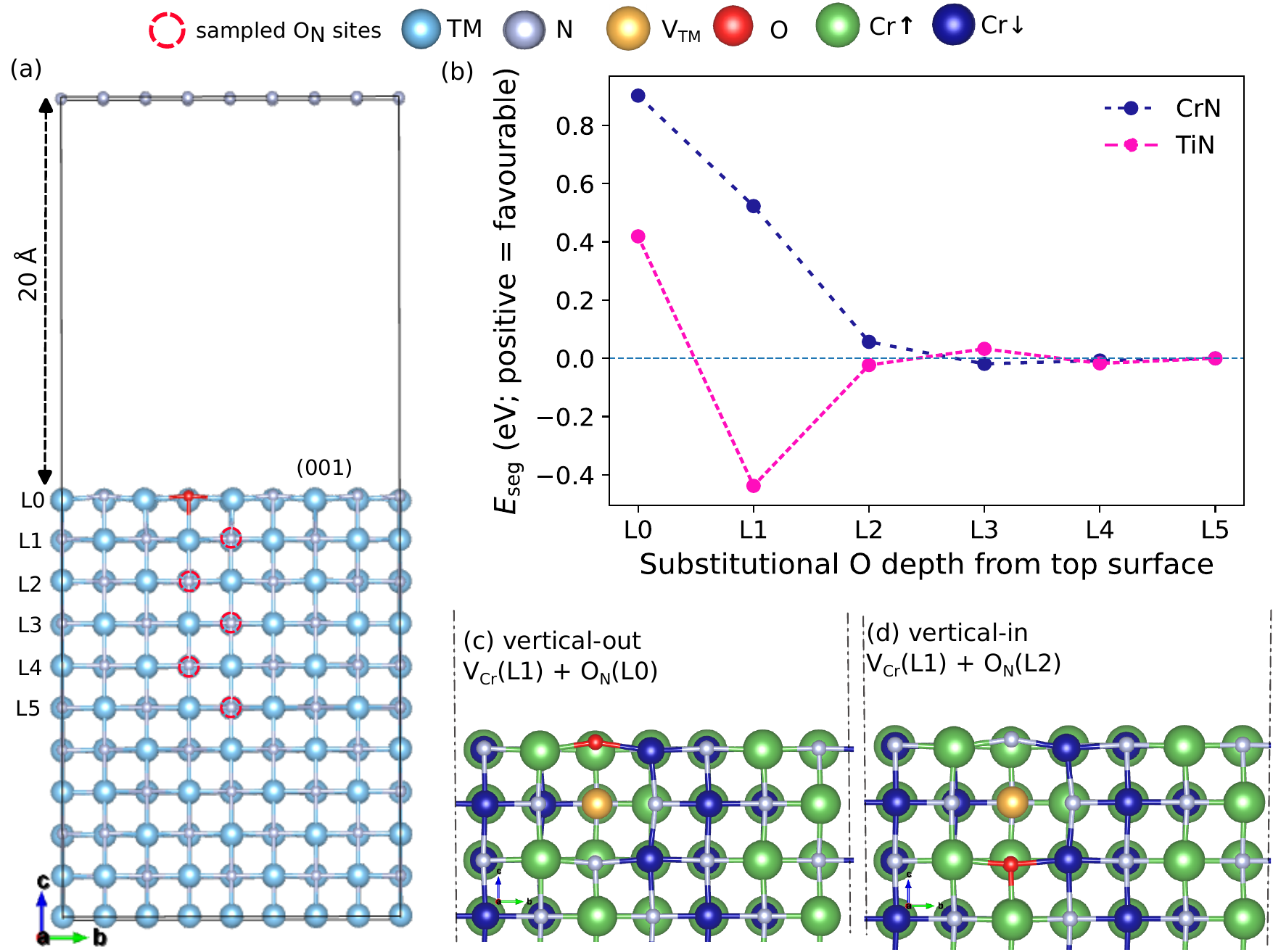} \caption{Surface oxygen thermodynamics and $V_{\mathrm{TM}}+\mathrm{O}_{\mathrm N}$ configurations. (a) Slab geometry and layer convention used to define substitutional-O depth, with $L0$ denoting the surface nitrogen layer and $L5$ the deepest sampled layer. (b) Segregation energy of isolated $\mathrm{O}_{\mathrm N}$ as a function of substitutional depth. (c,d) Relaxed $L1$ $V_\mathrm{Cr}+\mathrm{O}_{\mathrm N}$ vertical-out and vertical-in configurations, with oxygen occupying $L0$ and $L2$, respectively. Atomistic views are cropped from the simulation cells for clarity; straight lines are visual guides and do not denote cell boundaries.}

    \label{fig:surface_oxygen_thermo}

\end{figure}

The stability of a near-surface $V_{\mathrm{TM}}+\mathrm{O}_{\mathrm N}$ complex reflects two competing contributions. Substitutional oxygen is stabilised by segregation towards the surface, whereas its association with a $V_\mathrm{TM}$ depends on the relative vacancy and oxygen positions. To separate these effects, the segregation energy of the isolated $\mathrm{O}_{\mathrm N}$ was evaluated relative to the deepest sampled N layer, $L5$, with positive values indicating favourable stabilisation. The surface $L0$ site is the most stable substitutional-O position sampled in both materials, as shown in Figure~\ref{fig:surface_oxygen_thermo}(a,b). The segregation energies are $+0.902$~eV in CrN and $+0.419$~eV in TiN (Figure~\ref{fig:surface_oxygen_thermo}(b) and Table~S9 of the Supporting Information). The variation with depth is not monotonic. In CrN, $\mathrm{O}_{\mathrm N}$ is favourably stabilised at $L1$, with $E_{\mathrm{seg}}=+0.523$~eV, before approaching the interior reference. In TiN, by contrast, the $L1$ position lies $0.438$~eV above the $L5$ reference. The common feature is a pronounced energetic preference for substitutional oxygen in the surface nitrogen layer, with substantially larger surface stabilisation in CrN. This trend is consistent with the stronger atomic-O adsorption reported for CrN(001) relative to TiN(001), although the present calculations describe substitutional O segregation, whereas the earlier study considered surface adsorption \cite{Holec2017Nanobearing}. The preference for near-surface oxygen is also qualitatively consistent with experimental observations of oxide and oxynitride formation at TiN and CrN surfaces, although these experiments do not directly probe substitutional-$\mathrm{O}_{\mathrm N}$ segregation.

The association between $\mathrm{O}_{\mathrm N}$ and a metal vacancy is assessed by placing an isolated $\mathrm{O}_{\mathrm N}$ at the same oxygen depth as the reference in equation~\ref{eq:EassocSurf}. A positive association energy indicates a stronger thermodynamic preference for $\mathrm{O}_{\mathrm N}$ and $V_{\mathrm{TM}}$ to remain associated. The largest resulting association energy in CrN is obtained for $V_{\mathrm{Cr}}$ in the $L1$ layer with a 1NN oxygen directed inward towards $L2$, $E_{\mathrm{assoc}}=1.329$~eV. In TiN, the largest value, $0.880$~eV, occurs for $V_{\mathrm{Ti}}$ in the $L0$ layer with the 1NN oxygen directed inward towards $L1$. The competition between association and surface segregation is particularly clear for an $L1$ metal vacancy, as illustrated by the vertical-out and vertical-in configurations in Figure~\ref{fig:surface_oxygen_thermo}(c,d).  In the vertical-out configuration, the 1NN oxygen lies in the $L0$ layer, whereas in the vertical-in configuration it lies in $L2$. Moving the 1NN oxygen from the $L0$ site in the vertical-out configuration to $L2$ in the vertical-in configuration strengthens the interaction in both materials. The geometric O-vacancy separation decreases from $2.290$ to $2.229$~\AA{} in CrN and from $2.370$ to $2.202$~\AA{} in TiN. Energetically, this inward displacement increases the association by $0.378$~eV in CrN and $0.156$~eV in TiN. Simultaneously, moving oxygen away from $L0$ removes $0.845$~eV of segregation stabilisation in CrN and $0.442$~eV in TiN. The resulting vertical-in complex lies $0.468$~eV in CrN and $0.286$~eV in TiN, above the vertical-out complex. 

The preferred depth of $V_{\mathrm{TM}}$ provides an additional contribution to the stability of the complex. In both materials, $V_{\mathrm{TM}}$ is more stable in the first subsurface metal layer, L1, than in the L0 layer, by 0.344~eV in CrN and 0.526~eV in TiN \cite{bhattacharjee2026nativevacancy}. The preferred H-free $V_{\mathrm{TM}}+\mathrm{O}_{\mathrm N}$ configuration combines two tendencies: $V_{\mathrm{TM}}$ favours L1, while $\mathrm{O}_{\mathrm N}$ favours the L0 layer. This makes the L1-vacancy/L0-oxygen vertical-out geometry the lowest energy configuration considered in both materials. The competing L0-vacancy/L0-oxygen lateral configuration lies 0.229~eV higher in CrN and 0.350~eV higher in TiN. The broader set of H-free surface configurations is provided in Table~S10 of the Supporting Information.

\subsubsection{Geometry-dependent H binding at surface $V_{\mathrm{TM}}+\mathrm{O}_{\mathrm N}$ complexes}

\label{sec:surface_h_binding}

The strong depth dependence of the H-free defect stability motivates examining how H binding changes across these vacancy-oxygen configurations. The binding of single H was evaluated using the same molecular reference as in the bulk analysis. The clean surfaces retain the material contrast observed in the bulk. On pristine CrN(001), $E_{\mathrm{bind}}^{H_2}=+0.075$~eV, whereas the value for TiN is $-0.329$~eV (Table~S8 of the Supporting Information). The greater atomic-H affinity of CrN is qualitatively consistent with the calculations of Holec \textit{et al.} (2017), although their isolated-H reference and CrN magnetic description differ from those used in this study \cite{Holec2017Nanobearing}. The introduction of $V_\mathrm{TM}$ amplifies this difference. At $V_{\mathrm{Cr}}^{L0}$ and $V_{\mathrm{Cr}}^{L1}$, $E_{\mathrm{bind}}^{H_2}$ is $+0.907$ and $+1.379$~eV, respectively. The initial positions and relaxed single H configurations for vacancy-only surface sites in both materials are summarised in Table~S11 of the Supporting Information. The effect of $\mathrm{O}_{\mathrm N}$ on H affinity then depends on vacancy depth and orientation of the surrounding atoms (Table~S6 of the Supporting Information). 

The largest oxygen-induced changes occur for L0 vacancies, where the metal vacancy lies in the surface layer. In the CrN $L0$ lateral complex,
$E_{\mathrm{bind}}^{H_2}$ increases from $+0.907$~eV for
$V_{\mathrm{Cr}}^{L0}$ to $+1.726$~eV for
$V_{\mathrm{Cr}}^{L0}+\mathrm{O}_{\mathrm N}^{L0}$. The TiN lateral and vertical-in $L0$ configurations give $E_{\mathrm{bind}}^{H_2}=+0.308$ and $+0.252$~eV, representing increases of 0.746 and 0.690~eV
relative to $V_{\mathrm{Ti}}^{L0}$. Incorporation of $\mathrm{O}_{\mathrm N}$ changes $E_{\mathrm{bind}}^{H_2}$ from negative to positive for both TiN configurations. The response is markedly different for vacancies in the first subsurface layer. At $V_\mathrm{Cr}^{L1}$, oxygen changes $E_{\mathrm{bind}}^{H_2}$ by $-0.025$~eV in the vertical-in configuration and $-0.028$~eV at 3NN, while the vertical-out geometry is weakened by $0.486$~eV. The TiN $L1$ configurations show changes of $-0.086$~eV for the lateral geometry, $-0.175$~eV for vertical-out, and $+0.020$~eV at 3NN. Across the $V_{\mathrm{TM}}+\mathrm{O}_{\mathrm N}$ configurations considered, CrN retains favourable single H binding throughout, with $E_{\mathrm{bind}}^{H_2}$ ranging from $0.892$ to $1.726$~eV. In TiN, the two $L0$ complexes become favourable, while the $L1$ configurations remain in the range $-0.465$ to $-0.270$~eV. Unlike in the bulk, where $\mathrm{O}_{\mathrm N}$ changes single H binding by less than 0.02~eV, near the surface its effect can be large and depend on vacancy depth and local geometry.

\begin{figure}[htbp]    
\centering\includegraphics[width=\linewidth]{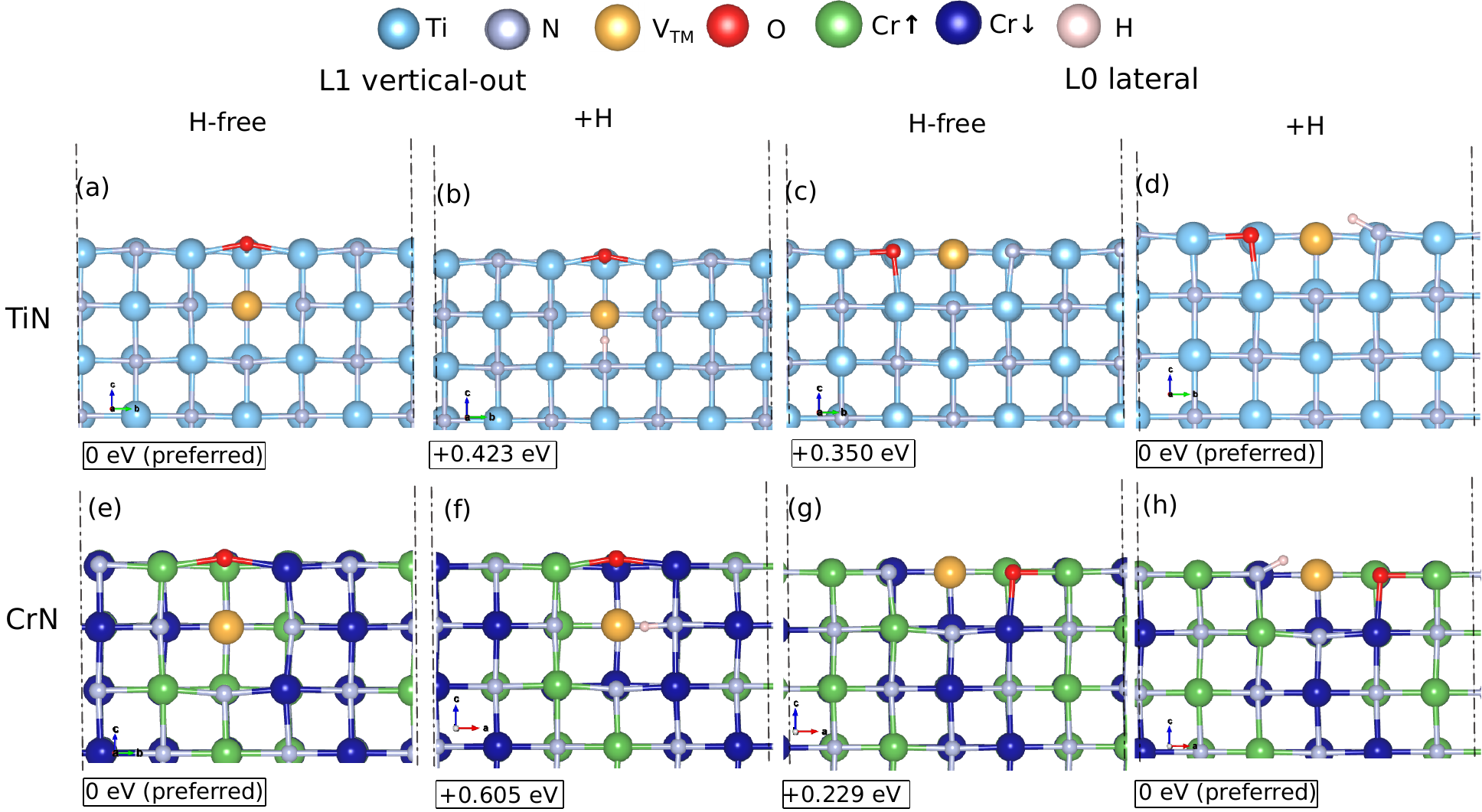} \caption{Relaxed $L1$ vertical-out and $L0$ lateral $V_{\mathrm{TM}}+\mathrm{O}_{\mathrm N}$ configurations in TiN (a-d) and CrN (e-h), shown before and after addition of one H atom. Panels (a,b,e,f) contain an $L1$ $V_\mathrm{TM}$ with $\mathrm{O}_{\mathrm N}$ in the $L0$ layer; panels (c,d,g,h) show the $L0$ lateral configuration. The H-containing structures were the lowest energy relaxed states identified for each $V_{\mathrm{TM}}+\mathrm{O}_{\mathrm N}$ configuration. Relative energies are referenced separately within the H-free and H-containing pairs for each material, with the lower-energy configuration in each pair set to $\Delta E_{\mathrm{rel}}=0$. Structures are cropped from the simulation cells; straight lines are visual guides and do not denote cell boundaries.} \label{fig:h_reordering}

\end{figure}

The relaxed geometries show that the stronger H binding at the surface vacancies does not arise from direct O-H coordination. Across the $V_{\mathrm{TM}}+\mathrm{O}_{\mathrm N}$ surface configurations considered, the lowest energy H-containing configuration was N-H-like, with nearest N-H distances between $1.032$ and $1.049$~\AA{}. The structural metrics are listed in Table~S6 of the Supporting Information. Among the configurations highlighted in Figure~\ref{fig:h_reordering}, the N-H distances are $1.032$~\AA{} for the TiN $L0$ lateral state and $1.037$~\AA{} for TiN $L1$ vertical-out, while the CrN distances are $1.033$ and $1.041$~\AA{}. The nearest H-O separations in these four states remain between $2.528$ and $3.622$~\AA{}, consistent with H residing in a neighbouring N-H environment while $\mathrm{O}_{\mathrm N}$ remains outside the preferred direct H coordination.

Hydrogen incorporation produces only a small displacement of the substitutional oxygen atom in these minima, ranging from $0.003$ to $0.019$~\AA{}. A large change in the H affinity at the surface vacancies occurs alongside minimal structural relaxation of the $\mathrm{O}_{\mathrm N}$ environment. Higher-energy O-H-like configurations were also obtained when H was initially placed near O. The closest energetic competitor occurs for the TiN $L1$ vertical-out complex, where an O-H-like structure with an O-H distance of $0.973$~\AA{} lies $0.140$~eV above the N-H-like minimum. The remaining O-H-like configurations identified are more separated in energy (Table~S7 and Figure~S3 of the Supporting Information). These comparisons indicate that $\mathrm{O}_{\mathrm N}$ modifies the local vacancy environment rather than providing a preferred direct O-H coordination site, with the strongest effect on H affinity occurring for $L0$ vacancies.

\subsubsection{Hydrogen-dependent thermodynamic reordering of $V_{\mathrm{TM}}+\mathrm{O}_{\mathrm N}$ surface configurations}

\label{sec:surface_h_reordering}

The geometry dependence of $E_{\mathrm{bind}}^{H_2}$ is sufficiently large that H incorporation changes which $V_{\mathrm{TM}}+\mathrm{O}_{\mathrm N}$ surface configuration is thermodynamically preferred. In the H-free state, the $L1$-vacancy/$L0$-oxygen vertical-out complex is preferred over the $L0$ lateral complex by $0.229$~eV in CrN and $0.350$~eV in TiN. The H-free $V_{\mathrm{TM}}+\mathrm{O}_{\mathrm N}$ energetics are summarised in Table~S5 of the Supporting Information. $E_{\mathrm{bind}}^{H_2}$ is higher for the $L0$ lateral configuration than for the $L1$ vertical-out configuration by 0.834~eV in CrN and 0.773~eV in TiN. The stronger H binding at the L0 lateral configuration is sufficient to reverse the ordering. After H incorporation, the L0 lateral configuration is lower in energy than the L1 vertical-out configuration by 0.605~eV in CrN and 0.423~eV in TiN (Tables S5 and S6 of the Supporting Information). The H-free and H-containing configurations are shown in Figure~\ref{fig:h_reordering}. A comparison of the H-containing total energies yields the same ordering, with the $L0$ lateral configuration forming the lowest energy H-containing state among the $V_{\mathrm{TM}}+\mathrm{O}_{\mathrm N}$ configurations considered in both materials.

This reversal occurs because the stronger H affinity of the $L0$ vacancy offsets its higher H-free energy and stabilises the lateral configuration after H incorporation. Whether this thermodynamic preference drives vacancy migration between $L1$ and $L0$, and on what timescale, requires investigation of the migration pathway and activation barrier. Compared with the bulk, the surface makes the effect of $\mathrm{O}_{\mathrm N}$ strongly geometry-dependent. In bulk TiN and CrN, $\mathrm{O}_{\mathrm N}$ stabilises $V_{\mathrm{TM}}$ complexes with negligible changes in single-H binding, whereas at $L0$ surface vacancies it can change H binding by approximately 0.7-0.8~eV.

\subsubsection{Sequential H incorporation at surface vacancy complexes}
\label{sec:surface_sequential_H}

\begin{figure}[htbp]
    \centering
    \includegraphics[width=\linewidth]{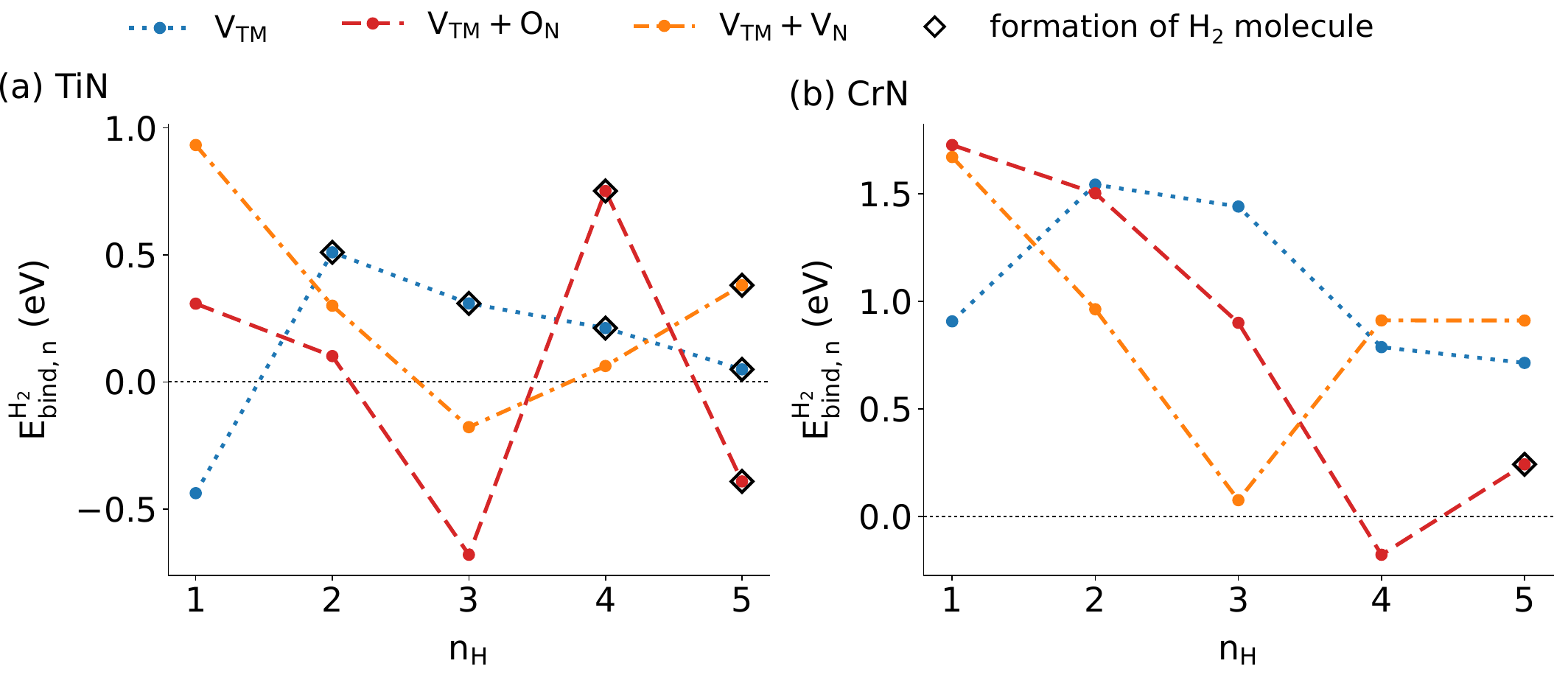}
    \caption{Incremental H binding during successive H addition to $L0$ surface vacancy environments in (a) TiN and (b) CrN. $E_{\mathrm{bind},n}^{H_2}$ is referenced to $\frac{1}{2}H_2$; positive values indicate favourable successive H addition relative to the molecular-H reference. The horizontal line at zero separates favourable and unfavourable successive H addition relative to $\frac{1}{2}H_2$.}
    \label{fig:surface_sequential_H}
\end{figure}

Using the lowest energy single H configuration as the starting point, additional H atoms were introduced one at a time into the L0 vacancy environments up to five H atoms. At each H content, the lowest energy relaxed configuration identified was used to calculate $E_{\mathrm{bind},n}^{H_2}$, while higher-energy configurations were retained where needed to compare atomic-H configurations with configurations containing a short H-H pair in the bulk or molecular H$_2$ at the surface. The resulting incremental binding energies are shown in Figure~\ref{fig:surface_sequential_H}, and Table~S13 lists the configurations used at each H content together with both reference energies.

\begin{figure}[h]
    \centering
    \includegraphics[width=0.9\linewidth]{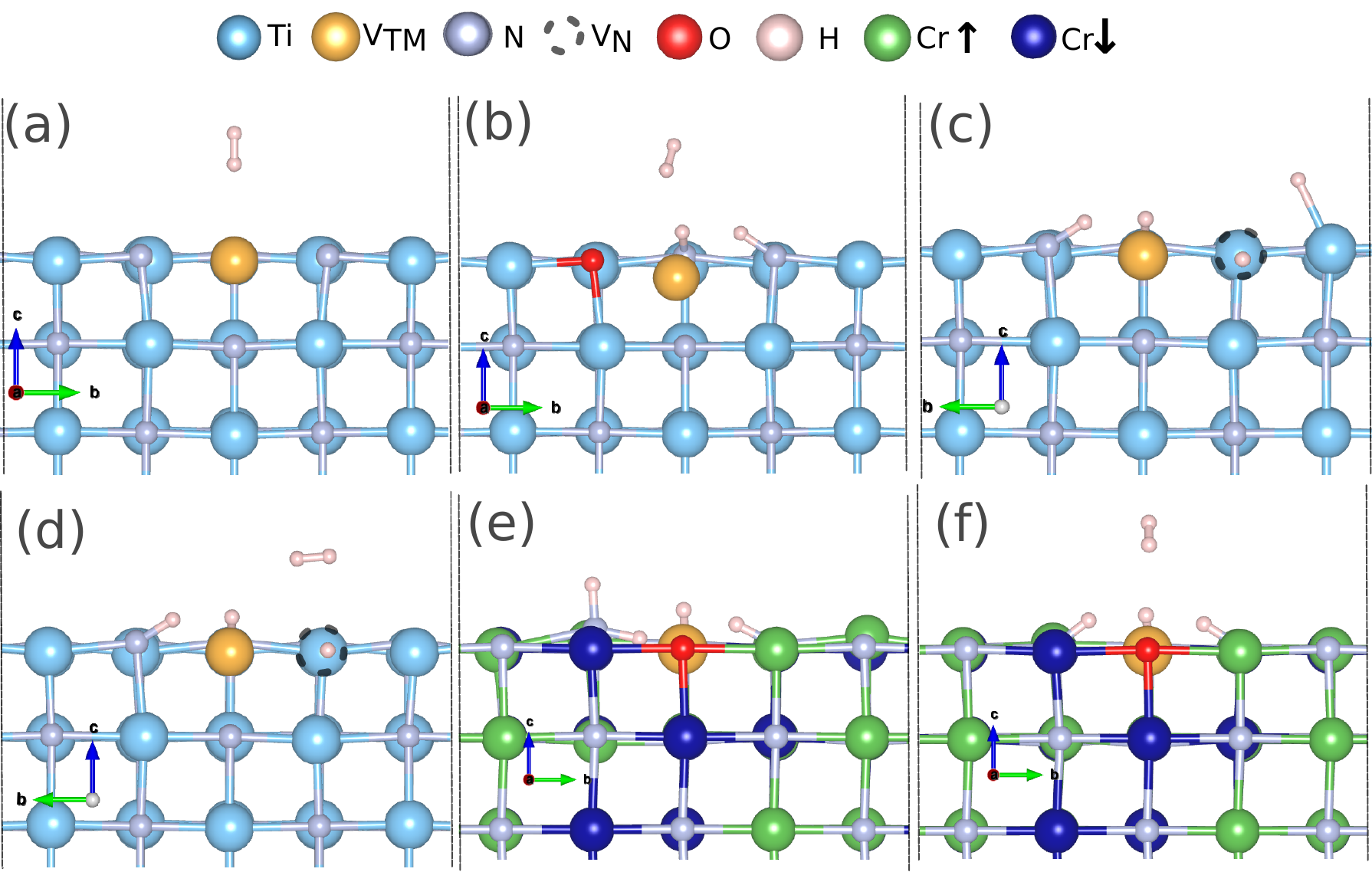}
    \caption{Relaxed surface configurations illustrating the onset of molecular H$_2$ formation. (a) TiN $V_{\mathrm{Ti}}^{L0}$ with two H atoms; (b) TiN $V_{\mathrm{Ti}}^{L0}+O_{\mathrm N}$ with four H atoms; (c,d) TiN $V_{\mathrm{Ti}}^{L0}+V_{\mathrm N}$ with four and five H atoms, respectively; and CrN $V_{\mathrm{Cr}}^{L0}+O_{\mathrm N}$ with (e) four and (f) five H atoms, respectively. Different regions of the TiN(001) and CrN(001) slabs are shown, with the views selected to keep the molecular H$_2$ species and their surrounding defect environments visible. Atomistic views are cropped from the simulation cells; straight lines are visual guides and do not denote cell boundaries. }
    \label{fig:surface_sequential_structures}
\end{figure}

At the surface $V_{\mathrm{Ti}}^{L0}$ vacancy, the lowest-energy configuration already contains a surface-bound H$_2$-like species at two H atoms. The single H state has $E_{\mathrm{bind}}^{H_2}=-0.438$~eV. The addition of the second H produces molecular H$_2$ with $d_{\mathrm{H-H}}=0.733$~\AA{} and $E_{\mathrm{bind},2}^{H_2}=+0.510$~eV, while the competing atomic two N-H configuration lies 0.303~eV higher in energy (Figure~\ref{fig:surface_sequential_structures} (a)). The lowest energy configurations at three, four, and five H atoms were found to contain molecular H$_2$, with incremental binding energies of $+0.309$, $+0.212$, and $+0.049$~eV, respectively. The energetic preference for molecular H$_2$ formation increases with H content, with the fully atomic four H configuration lying 1.145~eV higher. In $V_{\mathrm{Ti}}+\mathrm{O}_{\mathrm N}$, H remains atomic through the addition of three H atoms, with incremental binding energies of $+0.308$, $+0.102$, and $-0.680$~eV for the first, second, and third H atoms, respectively. At four H atoms, the lowest energy state contains molecular H$_2$ with $d_{\mathrm{H-H}}=0.735$~\AA{} together with two N-H-like H atoms, and has an incremental binding energy of $+0.752$~eV (Figure~\ref{fig:surface_sequential_structures} b). The fully atomic four N-H state lies 1.252~eV higher. The state with five H also contains molecular H$_2$ together with three N-H-like H atoms, although its fifth-H increment is unfavourable at $-0.392$~eV. In $V_{\mathrm{Ti}}+V_{\mathrm N}$, the configurations containing one to four H atoms remain atomic, with $E_{\mathrm{bind},n}^{H_2}=+0.933$, $+0.300$, $-0.178$, and $+0.063$~eV for the first, second, third, and fourth H atoms, respectively. In $V_{\mathrm{Ti}}+V_{\mathrm N}$, the five H configuration contains molecular H$_2$ with $d_{\mathrm{H-H}}=0.763$~\AA{} and has $E_{\mathrm{bind},5}^{H_2}=+0.381$~eV (Figure~\ref{fig:surface_sequential_structures} c,d). The lowest atomic competitor with five H atoms lies 0.381~eV higher.

In CrN, at $V_{\mathrm{Cr}}^{L0}$, $E_{\mathrm{bind},n}^{H_2}$ remains positive from the second through the fifth H atom, with values of +1.542, +1.440, +0.787, and +0.714~eV, respectively, with no onset of molecular H$_2$. Despite favourability over the full range examined, the binding becomes progressively weaker as the H content increases. The relaxed structures contain two, three, four, and five separate N-H-like environments. $V_{\mathrm{Cr}}^{L0}+\mathrm{O}_{\mathrm N}^{L0}$ exhibits a different behaviour. $E_{\mathrm{bind},2}^{H_2}$ and $E_{\mathrm{bind},3}^{H_2}$ are $+1.502$ and $+0.900$~eV, but $E_{\mathrm{bind},4}^{H_2}$ decreases to $-0.177$~eV, making this addition unfavourable relative to $\frac{1}{2}H_2$. At $V_{\mathrm{Cr}}+\mathrm{O}_{\mathrm N}$, molecular H$_2$ coexists with three N-H-like H atoms in the lowest energy five H configuration, for which $E_{\mathrm{bind},5}^{H_2}=+0.243$~eV (Figure~\ref{fig:surface_sequential_structures} e,f). A fully atomic state with five H atoms lies 0.191~eV higher, and the lowest O-H-containing configuration lies 0.877~eV above the five H minimum. The combined fourth- and fifth-H contribution is slightly favourable, $E_{\mathrm{bind},4}^{H_2}+E_{\mathrm{bind},5}^{H_2}=+0.066$~eV. The $V_{\mathrm{Cr}}+V_{\mathrm N}$ configuration with five H atoms remains atomic, with four N-H like H atoms and one $V_{\mathrm N}$-associated H. The molecular and surface reference binding energies are $E_{\mathrm{bind},5}^{H_2}=+0.911$~eV and $E_{\mathrm{bind},5}^{\mathrm{surf}}=+0.836$~eV, respectively. Table~S14 lists the energy differences between the competing configurations.

$E_{\mathrm{bind},n}^{\mathrm{surf}}$ compares H binding in the vacancy environment with H adsorbed at its lowest-energy site on the pristine surface. The energy of H adsorbed at this pristine surface site can be compared with the molecular-H$_2$ reference, $\frac{1}{2}E(\mathrm{H}_2)$. On TiN(001), adsorbed H lies 0.329~eV above this reference, whereas on CrN(001) it lies 0.075~eV below it. Thus, H adsorption is unfavourable on pristine TiN(001) but slightly favourable on pristine CrN(001), relative to molecular H$_2$. At $V_{\mathrm{Cr}}^{L0}$, the surface-referenced binding remains favourable for the second through fifth H atoms, with values of $+1.467$, $+1.365$, $+0.712$, and $+0.639$~eV. The progressive decrease indicates that the thermodynamic driving force for trapping each additional H atom weakens as the vacancy environment fills, although further H accumulation remains favourable relative to H on the pristine surface over the full range examined. In $V_{\mathrm{Cr}}+\mathrm{O}_{\mathrm N}$, the values are $+1.427$, $+0.825$, $-0.252$, and $+0.168$~eV. The fourth H is unfavourable relative to both reference states, but the fifth H is favourable relative to both.

At $V_{\mathrm{Ti}}^{L0}$, $E_{\mathrm{bind},1}^{\mathrm{surf}}=-0.109$~eV, whereas the values for the second through fifth H are $+0.839$, $+0.638$, $+0.541$, and $+0.378$~eV. Thus, once the second H is incorporated, the defect remains preferred over the pristine-surface H state, but the energetic preference for further H accumulation progressively decreases. At $V_{\mathrm{Ti}}+V_{\mathrm N}$, $E_{\mathrm{bind},3}^{H_2}=-0.178$~eV while $E_{\mathrm{bind},3}^{\mathrm{surf}}=+0.151$~eV, so the defect environment remains energetically preferred over the pristine-surface H state for the third H atom even though incorporation from the molecular-H reference is unfavourable. In $V_{\mathrm{Ti}}+\mathrm{O}_{\mathrm N}$, $E_{\mathrm{bind},3}^{\mathrm{surf}}=-0.351$~eV and $E_{\mathrm{bind},5}^{\mathrm{surf}}=-0.063$~eV, making these two additions unfavourable relative to both reference states.

The Hirshfeld populations distinguish localised atomic-H states from the molecular H$_2$ species formed at the surface. At $V_{\mathrm{Ti}}^{L0}$, the molecular H$_2$ species in the two H configuration has a mean H charge of +0.188 e, compared with +0.560 e for the competing atomic two N-H configuration. At five H atoms, the molecular H$_2$ species in $V_{\mathrm{Cr}}+O_{\mathrm N}$ and $V_{\mathrm{Ti}}+O_{\mathrm N}$ have mean H charges of
+0.153 and +0.178 e, respectively, while the coexisting N-H-like H atoms carry +0.526 and +0.531 e. The five H $V_{\mathrm{Ti}}+V_{\mathrm N}$ configuration also contains a surface-bound H$_2$ like species with a separation of 0.763 \AA{} and a mean H charge of +0.408 e. The positive charges indicate polarisation by the surrounding defect environment, so these species are not electronically equivalent to isolated neutral H$_2$. Moreover, the short H-H pair in the bulk remains embedded within the defect environment, whereas at the surface the H$_2$ molecule relaxes above the defect complex. The Hirshfeld charge on $\mathrm{O}_{\mathrm N}$ decreases from $+0.396$ to $+0.308\,e$ in CrN and from $+0.361$ to $+0.317\,e$ in TiN as the H content increases from the H-free state to five H atoms. The H- and O-population descriptors are supplied in Tables~S15 and S17 of the Supporting Information. Outside the molecular H$_2$ species, the atomic-H component is preferentially coordinated to neighbouring N sites, with no preferred direct O-H coordination. At higher H contents, the Cr spin moments in CrN change markedly. Across $V_{\mathrm{Cr}}$, $V_{\mathrm{Cr}}+\mathrm{O}_{\mathrm N}$, and $V_{\mathrm{Cr}}+V_{\mathrm N}$, $\max|m_{\mathrm{Cr}}|$ lies between $2.916$ and $2.930\,\mu_{\mathrm B}$ at three H atoms and increases to $3.755$-$3.766\,\mu_{\mathrm B}$ at four H atoms. Similar values persist at five H atoms, reaching $3.783\,\mu_{\mathrm B}$ for $V_{\mathrm{Cr}}+V_{\mathrm N}$. The values are listed in Table~S16 of the Supporting Information.

Relative to the bulk, surface exposure promotes molecular H$_2$ formation in TiN as it appears at $V_{\mathrm{Ti}}^{L0}$ and $V_{\mathrm{Ti}}+\mathrm{O}_{\mathrm N}$, while its onset at $V_{\mathrm{Ti}}+V_{\mathrm N}$ shifts from four to five H atoms. In CrN, all bulk $V_{\mathrm{Cr}}$ environments retain atomic H through six H atoms, whereas surface molecular H$_2$ appears only at $V_{\mathrm{Cr}}+\mathrm{O}_{\mathrm N}$ with five H atoms. Experimental studies provide some support for the hydrogen-barrier performance of CrN coatings, although the results depend on the coating and testing conditions. In a direct comparison of CrN- and TiN-coated aluminium alloys, the CrN-coated specimens showed smaller reductions in several mechanical properties after 12~h of hydrogen charging under the reported deposition conditions. After 24~h, both coatings showed further deterioration associated with coating delamination \cite{Heo2023CrNTiN}. Separate permeation measurements also showed that dense CrN coatings reduce hydrogen diffusion and permeability through steel substrates relative to the uncoated material \cite{Liu2022FabricationCoatings}. Similarly, CrN coatings were reported to suppress hydrogen permeation into aluminium alloys, although hydrogen blistering and delamination occurred at the coating-substrate interface during charging \cite{Shin2023EffectFCEVs}. These studies indicate that CrN can reduce hydrogen incorporation and delay substrate embrittlement under specific conditions, but do not establish a universal reduction in hydrogen uptake or exclude hydrogen accumulation at coating interfaces.

\FloatBarrier
\section{Conclusions}

\label{sec:conclusions}

The calculations identify distinct roles for metal vacancies and substitutional oxygen in hydrogen binding in TiN and CrN. In the bulk, $\mathrm{O}_{\mathrm N}$ strongly associates with $V_{\mathrm{TM}}$, particularly in CrN, but changes single-H binding negligibly. The metal vacancy instead controls the large material-dependent difference in H affinity, as binding relative to molecular H$_2$ changes from $-0.297$~eV at $V_{\mathrm{Ti}}$ in TiN to $+1.180$~eV at $V_{\mathrm{Cr}}$ in CrN. This difference arises mainly from a more favourable H-host interaction at $V_{\mathrm{Cr}}$, with its lower host-deformation cost providing a secondary contribution.

Successive H binding depends on the local atomic arrangement and varies non- monotonically in several vacancy environments. H already dissolved in the nitride can remain energetically stabilised at a vacancy even when further incorporation from molecular H$_2$ is unfavourable. This distinction is especially relevant to CrN, where strong atomic-H affinity favours local retention and may reduce the fraction of mobile H; the effect on transport, however, also depends on migration and kinetics. In CrN, the maximum absolute local Cr Hirshfeld spin moment increases markedly at four H atoms in the sampled vacancy environments.

Hydrogen speciation differs between the two nitrides and between bulk and surface environments. In bulk TiN, a short H-H pair is found only at $V_{\mathrm{Ti}}+V_{\mathrm N}$, first becoming marginally preferred at four H atoms; the fully atomic competitor lies just 0.033~eV higher. The other TiN environments and all three CrN environments retain atomic H through six H atoms. At the surface, molecular H$_2$ is favoured from two H atoms at $V_{\mathrm{Ti}}^{L0}$, four at $V_{\mathrm{Ti}}+\mathrm{O}_{\mathrm N}$, and five at $V_{\mathrm{Ti}}+V_{\mathrm N}$. In CrN, it appears only at $V_{\mathrm{Cr}}+\mathrm{O}_{\mathrm N}$ with five H atoms. The bulk H-H pair remains embedded in the defect environment, whereas surface H$_2$ relaxes above the defect and remains polarised by its surroundings.

Although $\mathrm{O}_{\mathrm N}$ modifies vacancy association, neighbouring N sites remain the preferred direct H-binding environments. Its influence on surface H binding is strongly geometry-dependent as seen for $L0$ vacancy complexes, where oxygen strengthens single-H binding by approximately 0.7-0.8~eV. H incorporation also reverses the relative stability of competing $V_{\mathrm{TM}}+\mathrm{O}_{\mathrm N}$ configurations, making the $L0$ lateral geometry preferred over the H-free $L1$ vertical-out geometry. These results show that hydrogen retention and molecular-H formation in TiN and CrN coatings depend on vacancy type, depth, distribution and local oxygen incorporation. Molecular H$_2$ formation in near-surface defects may provide an atomistic route to accumulation in larger defect volumes. Whether this leads to internal pressure, cavity growth, delamination or blistering depends on defect aggregation, interfaces, hydrogen transport and mechanical response, which are beyond the scope of the present calculations.

\section*{Conflicts of interest}
The authors declare no conflicts of interest.

\section*{Data availability}
The data underlying this study are provided in the Supplementary Information. The datasets containing the computational details will be in Zenodo and made publicly accessible upon publication (https://doi.org/10.5281/zenodo.25536867).

\section*{Acknowledgements}
This work was conducted at the Advanced Research Center for Nanolithography, a public–private partnership between the University of Amsterdam (UvA), Vrije Universiteit Amsterdam (VU), Rijksuniversiteit Groningen (RUG), the Netherlands Organization for Scientific Research (NWO), and the semiconductor equipment manufacturer ASML. This work made use of the Dutch national e-infrastructure with the support of the SURF Cooperative using grant no. EINF-17838 and by NWO Domain Science under grant number 2025.051. The authors thank SURF (www.surf.nl) for the support in using the National Supercomputer Snellius. E.O. is grateful for a WISE Fellowship from the NWO and support via Holland High Tech through a public-private partnership in research and development within the Dutch top sector of High-Tech Systems and Materials (HTSM).

\printbibliography
\clearpage


\section*{Supplementary material}

# Supplementary Information for “Oxygen and hydrogen interactions at native vacancy complexes in TiN and CrN: a first-principles study”


Barsha Bhattacharjee [a,b], Emilia Olsson [a,b]

[a] *Institute of Theoretical Physics, University of Amsterdam, Science Park 904, 1098 XH Amsterdam, Netherlands.*

[b] *Advanced Research Center for Nanolithography, Science Park 106, 1098 XG Amsterdam, Netherlands.*


**Table S1:** Chemical potentials used for defect formation energy calculations. The listed chemical potentials are absolute values in eV atom$^{-1}$. The O and H reservoirs correspond to the maximum allowed impurity chemical potentials under the host-growth limit, constrained by competing oxide and hydride phases.

| Material | Limit | Host bound | O bound | H bound | $\mu_{TM}$ | $\mu_N$ | $\mu_O$ | $\mu_H$ |
| --- | --- | --- | --- | --- | --- | --- | --- | --- |
| TiN | N-rich | N elemental | $TiO_2$ | H elemental | −1587.169 | −270.705 | −437.153 | −15.809 |
| TiN | Ti-rich/N-poor | $Ti_2N$ | TiO | $TiH_2$ | −1584.058 | −273.816 | −439.064 | −16.325 |
| CrN | N-rich | N elemental | $Cr_2O_3$ | H elemental | −2363.132 | −270.705 | −436.765 | −15.809 |
| CrN | Cr-rich/N-poor | Cr elemental | $Cr_2O_3$ | $CrH_2$ | −2361.310 | −272.527 | −437.980 | −15.889 |

The values were used in $E_f = E_{\text{defect}} - E_{\text{host}} - \sum_i \Delta n_i \mu_i$, where $\Delta n_i > 0$ denotes atoms added to the defective supercell and $\Delta n_i < 0$ denotes atoms removed.

**Table S2:** Reference formation energies for neutral bulk defects under the phase-stable N-poor and N-rich chemical-potential limits used in this work. The configuration column identifies the lowest-energy relaxed state used for each defect composition. Values are DFT total-energy formation energies in eV, without finite-temperature corrections.

| Defect | Lowest energy configuration | $E_{\text{f}}^{\text{N-poor}}$ | $E_{\text{f}}^{\text{N-rich}}$ |
| --- | --- | --- | --- |
| **TiN** | | | |
| $H_i$ | Split-$\langle 111 \rangle$/off-centre Ti-associated interstitial [1] | 2.804 | 2.287 |
| $\text{O}_{\text{N}}$ | Isolated substitutional O on an N lattice site [2] | −0.093 | 1.106 |
| $V_{\text{Ti}} + H$ | N-H like H adjacent to a Ti vacancy | 4.038 | 0.411 |
| $V_{\text{Ti}} + \text{O}_{\text{N}}$ | 1NN $V_{\text{Ti}} + O_{\text{N}}$ complex [3] | 2.513 | 0.601 |
| $V_{\text{Ti}} + \text{O}_{\text{N}} + H$ | 1NN $V_{\text{Ti}} + O_{\text{N}}$ complex with N-H like H | 3.340 | 0.912 |
| $V_{\text{Ti}} + V_{\text{N}}$ | 1NN Ti-N divacancy | 2.556 | 2.556 |
| $V_{\text{Ti}} + V_{\text{N}} + H$ | 1NN Ti-N divacancy with the lowest mixed/interstitial-like H state | 2.421 | 1.905 |
| **CrN** | | | |
| $H_i$ | Off-centre $C_{3v}$ N-H like interstitial [4] | 2.065 | 1.985 |
| $\text{O}_{\text{N}}$ | Isolated substitutional O on an N lattice site | −0.167 | 0.441 |
| $V_{\text{Cr}} + H$ | N-H like H adjacent to a Cr vacancy | 4.317 | 2.414 |
| $V_{\text{Cr}} + \text{O}_{\text{N}}$ | 1NN $V_{\text{Cr}} + O_{\text{N}}$ complex [5] | 3.692 | 2.478 |
| $V_{\text{Cr}} + \text{O}_{\text{N}} + H$ | 1NN $V_{\text{Cr}} + O_{\text{N}}$ complex with N-H like H | 2.577 | 1.282 |
| $V_{\text{Cr}} + V_{\text{N}}$ | 1NN Cr-N divacancy | 4.688 | 4.688 |
| $V_{\text{Cr}} + V_{\text{N}} + H$ | 1NN Cr-N divacancy with N-H like H | 3.673 | 3.592 |

# Bulk structural comparisons

**Table S3:** Lowest-energy one H states and lowest O-H like competitors at bulk $V_{\mathrm{TM}} + O_{\mathrm{N}}$ complexes. $E_{\mathrm{bind}}^{H_2}$ is referenced to $\frac{1}{2}H_2$. $\Delta E_{\mathrm{O-H}}$ is the energy of the lowest O-H like state relative to the minimum for the same $V_{\mathrm{TM}} + O_{\mathrm{N}}$ configuration. A dash indicates that no O-H like relaxed minimum was identified.

| Material | O shell | Lowest H state | $E_{\mathrm{bind}}^{H_2}$ (eV) | $d_{\mathrm{H-N}}$ (Å) | $d_{\mathrm{H-O}}$ (Å) | $\Delta E_{\mathrm{O-H}}$ (eV) | $d_{\mathrm{O-H}}$ (Å) |
| --- | --- | --- | --- | --- | --- | --- | --- |
| CrN | 1NN | N-H like | 1.195 | 1.039 | 3.172 | 1.238 | 1.005 |
| CrN | 2NN | N-H like | 1.188 | 1.039 | 4.122 | 3.543 | 1.066 |
| CrN | 3NN | N-H like | 1.185 | 1.039 | 5.522 | - | - |
| TiN | 1NN | N-H like | -0.310 | 1.038 | 3.268 | 0.685 | 0.994 |
| TiN | 2NN | N-H like | -0.315 | 1.039 | 3.181 | 2.544 | 1.019 |
| TiN | 3NN | N-H like | -0.303 | 1.038 | 5.704 | 2.476 | 1.011 |

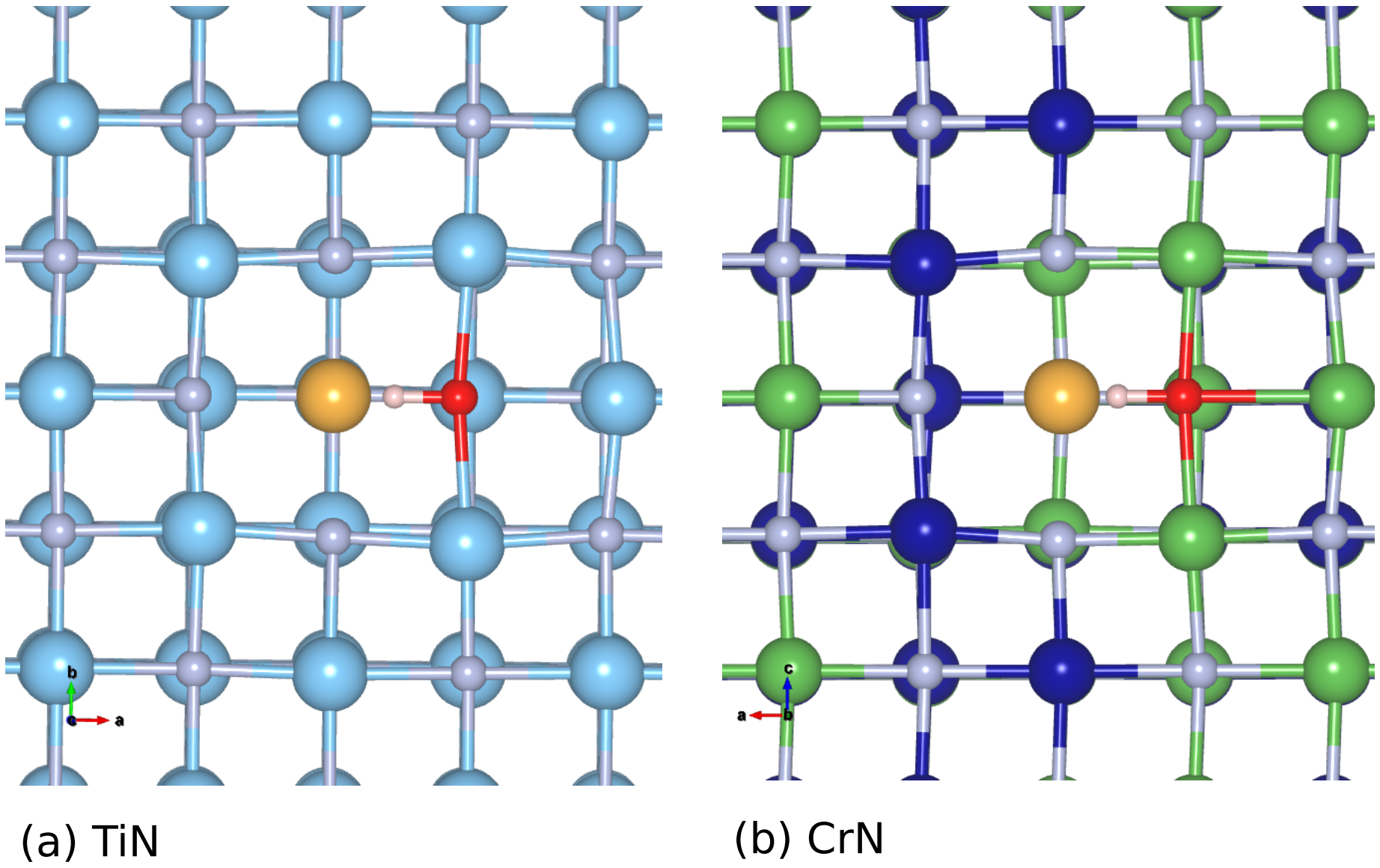


**Figure S1:** Lowest O-H like one-H competitors identified for the 1NN $V_{\mathrm{TM}} + \mathrm{O}_{\mathrm{N}}$ complex in (a) TiN and (b) CrN. These configurations lie 0.685 eV in TiN and 1.238 eV in CrN above the corresponding N-H like minima. The energy differences and bond lengths are listed in Table S3. Atomistic views are cropped from the simulation cells.

**Table S4:** Relaxed $V_{\mathrm{TM}} + 2\mathrm{O}_{\mathrm{N}}$ configurations. $\Delta E$ is relative to the lowest two-O arrangement in each material. The O-vacancy distances are measured in the final relaxed structures, while $\Delta r_O^{\mathrm{max}}$ is the largest displacement of either O atom from its initial position during relaxation. The relaxed configurations are shown in Figure S2.

| Material | Arrangement | Second-O shell | $\Delta E$ (eV) | $d_{O-V_{\mathrm{TM}}}^{\mathrm{min}}$ (Å) | $d_{O-V_{\mathrm{TM}}}^{\mathrm{max}}$ (Å) | $\Delta r_O^{\mathrm{max}}$ (Å) |
| --- | --- | --- | --- | --- | --- | --- |
| CrN | opposite-1NN | 1 | 0.000 | 2.182 | 2.207 | 0.127 |
| CrN | adjacent-1NN | 1 | 0.031 | 2.178 | 2.204 | 0.124 |
| CrN | 1NN+3NN | 3 | 0.688 | 2.185 | 4.590 | 0.113 |
| TiN | opposite-1NN | 1 | 0.000 | 2.224 | 2.234 | 0.111 |
| TiN | adjacent-1NN | 1 | 0.087 | 2.219 | 2.219 | 0.096 |
| TiN | 1NN+3NN | 3 | 0.627 | 2.202 | 4.717 | 0.079 |

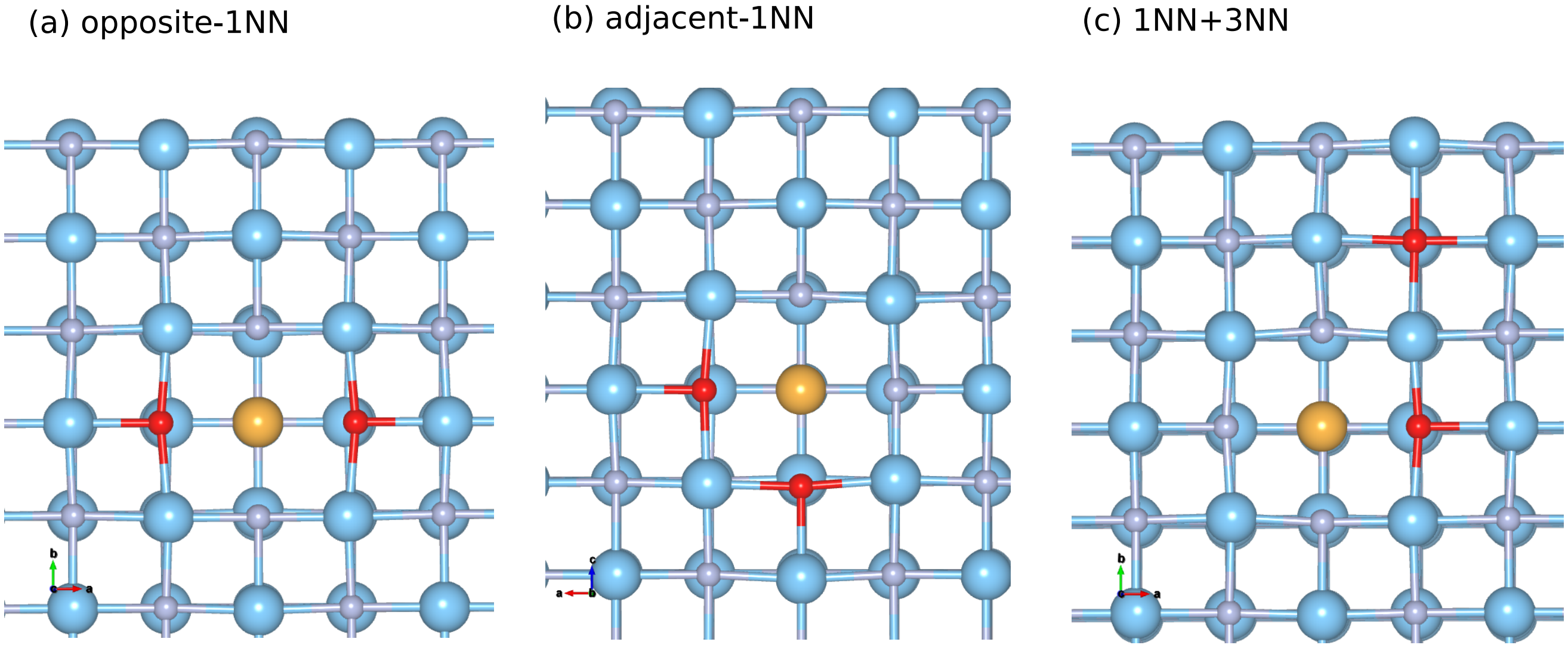



**Figure S2:** Relaxed two-oxygen arrangements around bulk $V_{\mathrm{TM}}$ (a) opposite-1NN, with both $O_{\mathrm{N}}$ atoms occupying opposite first nearest-neighbour sites (b) adjacent-1NN, with both $O_{\mathrm{N}}$ atoms occupying adjacent first nearest-neighbour sites and (c) 1NN+3NN, with one $O_{\mathrm{N}}$ at 1NN and the second at 3NN relative to $V_{\mathrm{TM}}$. Atomistic views are cropped from the simulation cells. The corresponding relative energies and O-vacancy distances are listed in Table S4.

## Surface thermodynamic and structural data

**Table S5:** H-free $V_{\mathrm{TM}} + O_{\mathrm{N}}$ configurations that define the competition between association of $O_{\mathrm{N}}$ with $V_{\mathrm{TM}}$, oxygen segregation, and metal-vacancy depth. $\Delta E$ is referenced to the $L1$ vertical-out configuration in each material.

| Material | $V_{\mathrm{TM}}$ depth | O depth | Geometry | $E_{\mathrm{assoc}}$ (eV) | $\Delta E$ (eV) |
|---|---|---|---|---:|---:|
| CrN | L1 | L0 | 1NN vertical-out | 0.951 | 0.000 |
| CrN | L1 | L2 | 1NN vertical-in | 1.329 | 0.468 |
| CrN | L0 | L0 | 1NN lateral | 1.067 | 0.229 |
| TiN | L1 | L0 | 1NN vertical-out | 0.368 | 0.000 |
| TiN | L1 | L2 | 1NN vertical-in | 0.524 | 0.286 |
| TiN | L0 | L0 | 1NN lateral | 0.544 | 0.350 |

**Table S6:** Lowest-energy one H state for each $V_{\mathrm{TM}} + \mathrm{O}_{\mathrm{N}}$ surface configuration considered. $\Delta E_{\mathrm{bind}}^{H_2}(O)$ is the change relative to the lowest-energy H state at $V_{\mathrm{TM}}$ at the same metal-vacancy depth. $\Delta r_O^{\mathrm{max}}$ is the displacement of O relative to the corresponding relaxed H-free $V_{\mathrm{TM}} + O_{\mathrm{N}}$ configuration.

| Material | $V_{\mathrm{TM}} + O_{\mathrm{N}}$ geometry | $E_{\mathrm{bind}}^{H_2}$ (eV) | $\Delta E_{\mathrm{bind}}^{H_2}(O)$ (eV) | $d_{\mathrm{H-N}}$ (Å) | $\Delta r_O^{\mathrm{max}}$ (Å) |
|---|---|---:|---:|---:|---:|
| CrN | L0, 1NN lateral | 1.726 | 0.819 | 1.033 | 0.004 |
| CrN | L1, 1NN vertical-in | 1.354 | -0.025 | 1.043 | 0.008 |
| CrN | L1, 1NN vertical-out | 0.892 | -0.486 | 1.041 | 0.019 |
| CrN | L1, 3NN | 1.350 | -0.028 | 1.044 | 0.003 |
| TiN | L0, 1NN lateral | 0.308 | 0.746 | 1.032 | 0.007 |
| TiN | L0, 1NN vertical-in | 0.252 | 0.690 | 1.033 | 0.013 |
| TiN | L1, 1NN lateral | -0.376 | -0.086 | 1.048 | 0.006 |
| TiN | L1, 1NN vertical-out | -0.465 | -0.175 | 1.037 | 0.009 |
| TiN | L1, 3NN | -0.270 | 0.020 | 1.049 | 0.012 |

**Table S7:** Lowest identified O-H like competitor for each $V_{\mathrm{TM}} + O_{\mathrm{N}}$ vacancy configuration for which an O-H like relaxed state was obtained. The energy is relative to the lowest H-containing state for the same $V_{\mathrm{TM}} + O_{\mathrm{N}}$ configuration. $\Delta r_O^{\max}$ is the displacement of O relative to the corresponding relaxed H-free $V_{\mathrm{TM}}+O_{\mathrm{N}}$ configuration. No O-H like relaxed minimum was identified for the CrN $L1$ 3NN configuration.

| Material | $V_{\mathrm{TM}} + O_{\mathrm{N}}$ geometry | $\Delta E$ (eV) | $E_{\mathrm{bind}}^{H_2}$ (eV) | $d_{\mathrm{H-O}}$ (Å) | $\Delta r_O^{\max}$ (Å) |
| --- | --- | --- | --- | --- | --- |
| CrN | L0, 1NN lateral | 1.323 | 0.403 | 0.993 | 0.238 |
| CrN | L1, 1NN vertical-in | 1.839 | -0.485 | 1.010 | 0.298 |
| CrN | L1, 1NN vertical-out | 0.405 | 0.487 | 0.998 | 0.396 |
| TiN | L0, 1NN lateral | 0.816 | -0.507 | 0.984 | 0.032 |
| TiN | L0, 1NN vertical-in | 1.382 | -1.131 | 0.996 | 0.317 |
| TiN | L1, 1NN lateral | 1.220 | -1.596 | 1.000 | 0.332 |
| TiN | L1, 1NN vertical-out | 0.140 | -0.605 | 0.973 | 0.322 |
| TiN | L1, 3NN | 2.988 | -3.257 | 1.049 | 0.043 |

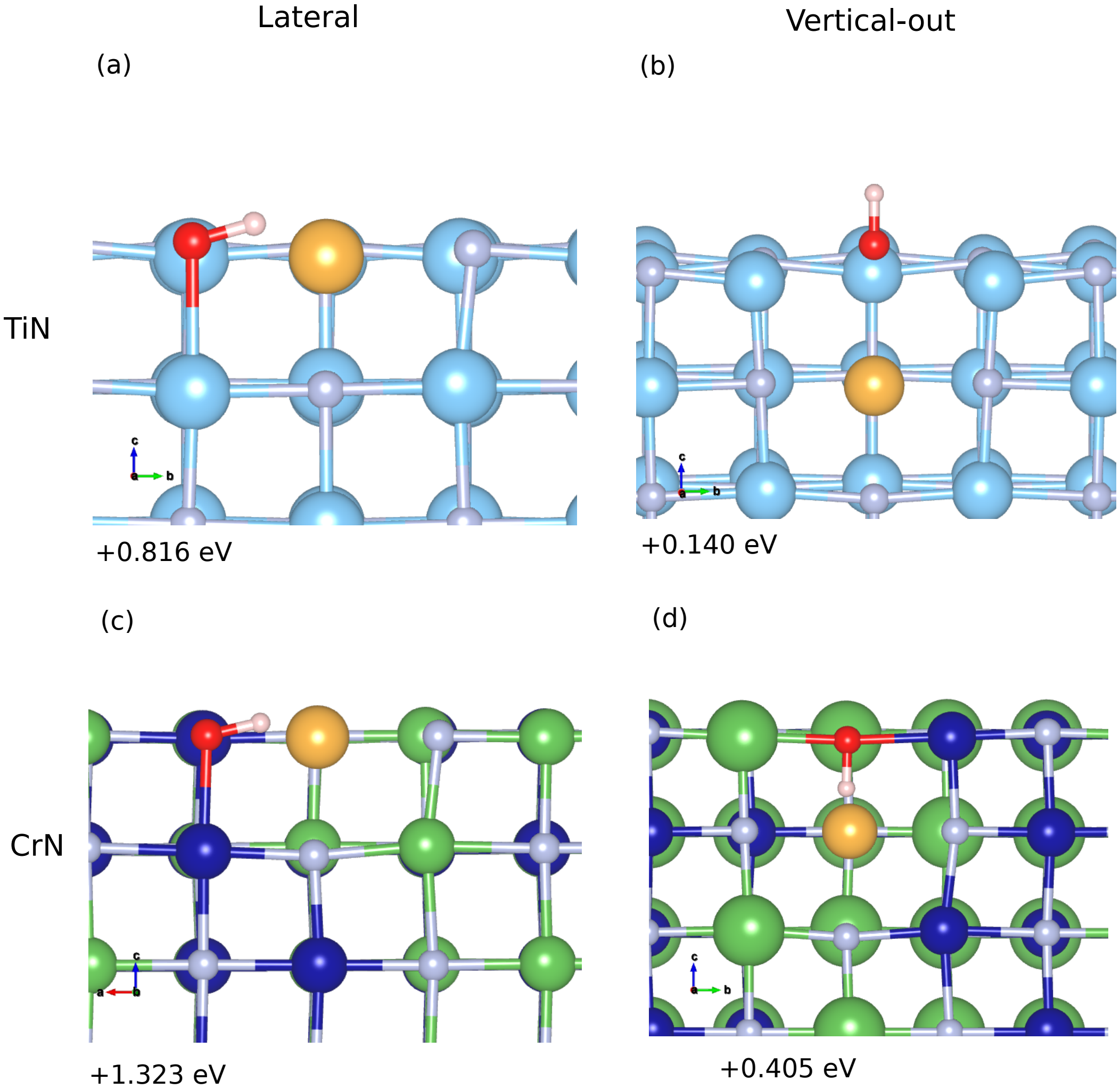


**Figure S3:** O-H like competitors at $V_{\mathrm{TM}} + O_{\mathrm{N}}$ surface vacancies. Energies of each O-H like state are indicated below the figures. Atomistic views are cropped from the simulation cells; straight lines are visual guides and do not denote cell boundaries.

# Additional bulk electronic-structure data

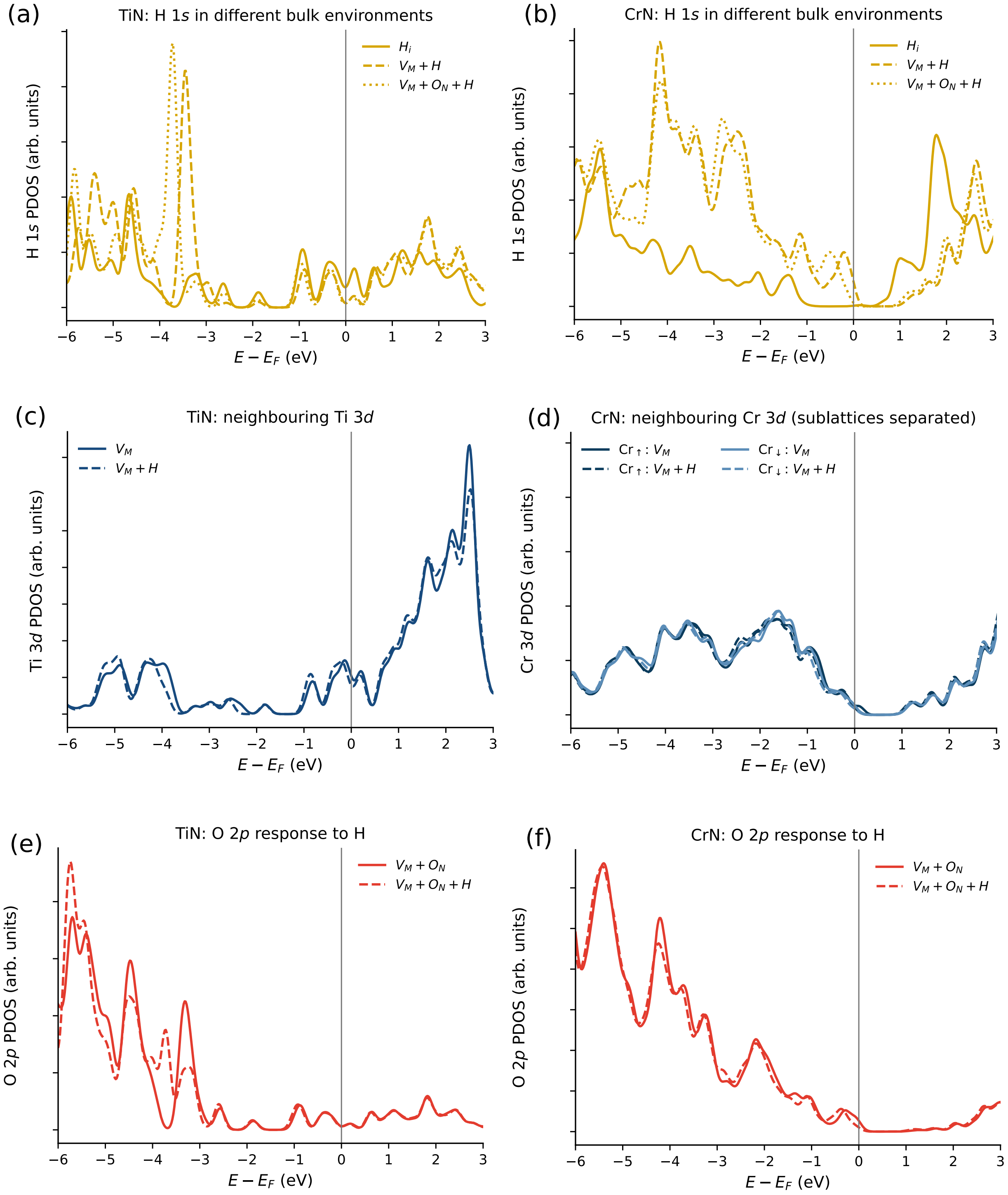


**Figure S4:** Additional projected densities of states supporting the bulk H-binding analysis. H 1$s$ projections compare interstitial H with H bound to $V_{\mathrm{TM}}$ and $V_{\mathrm{TM}} + O_{\mathrm{N}}$. Local metal-$d$ and O 2$p$ projections compare the same local environments before and after H incorporation. Energies are referenced to the corresponding Fermi level. (a,b) show H 1$s$ projections for $H_i$, $V_{\mathrm{TM}} + H$, and $V_{\mathrm{TM}} + \mathrm{O_N} + H$ in TiN and CrN, respectively; (c) local Ti $d$ states before and after H incorporation; (d) the corresponding Cr$\uparrow$ and Cr$\downarrow$ local $d$ states; and (e,f) O 2$p$ states before and after H incorporation in TiN and CrN.

## Calculation overview

The complete initial-configuration surveys for bulk defect association, one-H and two-H searches are provided in the accompanying repository. The Supporting Information retains the summary formation energies, lowest-energy configurations, and competing structures required to support the main-text discussion.

**Table S8:** Hydrogen adsorption configurations on the pristine surfaces. Positive $E_{\mathrm{bind}}^{H_2}$ denotes favourable adsorption relative to $\frac{1}{2}H_2$. The CrN tetrahedral-in initial configuration did not yield a converged relaxed structure and is therefore omitted from the energetic comparison.

| Material | Initial H position | $\Delta E$ (eV) | $E_{\mathrm{bind}}^{H_2}$ (eV) | $d_{\mathrm{H-N}}^{\mathrm{min}}$ (Å) |
| --- | --- | ---: | ---: | ---: |
| CrN | metal-N bridge | 0.000 | 0.075 | 1.035 |
| CrN | N top | 0.013 | 0.062 | 1.035 |
| CrN | metal top | 1.170 | -1.095 | 2.790 |
| CrN | hollow | 1.181 | -1.106 | 2.788 |
| TiN | metal top | 0.000 | -0.329 | 2.810 |
| TiN | metal-N bridge | 0.019 | -0.348 | 2.811 |
| TiN | N top | 0.138 | -0.467 | 1.034 |
| TiN | hollow | 0.592 | -0.921 | 2.237 |
| TiN | tetrahedral-in | 1.825 | -2.154 | 1.962 |

**Table S9:** Segregation energies of isolated substitutional $\mathrm{O_N}$, referenced to the deepest sampled layer, $L5$, using $E_{\mathrm{seg}}(L) = E(\mathrm{O}_{\mathrm{N}}^{L5}) - E(\mathrm{O}_{\mathrm{N}}^{L})$. Positive values denote favourable stabilization relative to $L5$.

| Material | O depth | $E_{\mathrm{seg}}$ (eV) |
| --- | ---: | ---: |
| CrN | L0 | +0.902 |
| CrN | L1 | +0.523 |
| CrN | L2 | +0.057 |
| CrN | L3 | -0.019 |
| CrN | L4 | -0.007 |
| CrN | L5 | 0.000 |
| TiN | L0 | +0.419 |
| TiN | L1 | -0.438 |
| TiN | L2 | -0.023 |
| TiN | L3 | +0.033 |
| TiN | L4 | -0.017 |
| TiN | L5 | 0.000 |

**Table S10:** H-free $V_{\mathrm{TM}} + \mathrm{O_N}$ surface configurations. Association energies use the isolated $\mathrm{O_N}$ reference at the same O depth. $\Delta E_{L_M}$ is relative to the lowest complex at the same metal-vacancy depth.

| Material | $V_{\mathrm{TM}}$ depth | O depth / shell | Orientation | $E_{\mathrm{assoc}}$ (eV) | $\Delta E_{L_M}$ (eV) |
| --- | --- | --- | --- | ---: | ---: |
| CrN | L0 | L0 / 1NN | lateral | 1.067 | 0.000 |
| CrN | L0 | L0 / 3NN | lateral | 0.564 | 0.502 |
| CrN | L0 | L1 / 1NN | vertical-in | 0.890 | 0.556 |
| CrN | L0 | L1 / 2NN | vertical-in | 0.143 | 1.303 |
| CrN | L1 | L0 / 1NN | vertical-out | 0.951 | 0.000 |
| CrN | L1 | L0 / 2NN | vertical-out | 0.643 | 0.308 |
| CrN | L1 | L2 / 1NN | vertical-in | 1.329 | 0.468 |

| Material | $V_{\mathrm{TM}}$ depth | O depth / shell | Orientation | $E_{\mathrm{assoc}}$ (eV) | $\Delta E_{L_M}$ (eV) |
|---|---|---|---|---|---|
| CrN | L1 | L1 / 1NN | lateral | 0.821 | 0.509 |
| CrN | L1 | L1 / 3NN | lateral | 0.251 | 1.080 |
| TiN | L0 | L0 / 1NN | lateral | 0.544 | 0.000 |
| TiN | L0 | L0 / 3NN | lateral | 0.073 | 0.471 |
| TiN | L0 | L1 / 1NN | vertical-in | 0.880 | 0.521 |
| TiN | L0 | L1 / 2NN | vertical-in | 0.003 | 1.398 |
| TiN | L1 | L0 / 1NN | vertical-out | 0.368 | 0.000 |
| TiN | L1 | L2 / 1NN | vertical-in | 0.524 | 0.286 |
| TiN | L1 | L1 / 1NN | lateral | 0.610 | 0.614 |
| TiN | L1 | L2 / 2NN | vertical-in | -0.020 | 0.830 |
| TiN | L1 | L1 / 3NN | lateral | 0.016 | 1.209 |

**Table S11:** Hydrogen binding configurations at surface $V_{\mathrm{TM}}$ sites. $\Delta E$ is the relaxed-state energy relative to the lowest-energy H configuration at the same vacancy depth.

| Material | $V_{\mathrm{TM}}$ depth | Initial H position | $E_{\mathrm{bind}}^{H_2}$ (eV) | $\Delta E$ (eV) | $d_{\mathrm{H-N}}^{\mathrm{min}}$ (Å) |
|---|---|---|---|---|---|
| CrN | L0 | tetrahedral-in | 0.907 | 0.000 | 1.043 |
| CrN | L0 | near N | 0.901 | 0.006 | 1.044 |
| CrN | L0 | vacancy centre | 0.901 | 0.006 | 1.044 |
| CrN | L1 | near N | 1.379 | 0.000 | 1.044 |
| CrN | L1 | vacancy centre | 1.374 | 0.005 | 1.044 |
| CrN | L1 | tetrahedral-in | 0.852 | 0.527 | 1.042 |
| TiN | L0 | near N | -0.438 | 0.000 | 1.041 |
| TiN | L0 | tetrahedral-in | -0.452 | 0.014 | 1.041 |
| TiN | L0 | vacancy centre | -0.462 | 0.024 | 1.042 |
| TiN | L0 | tetrahedral-out | -0.898 | 0.460 | 1.454 |
| TiN | L1 | tetrahedral-out | -0.290 | 0.000 | 1.049 |
| TiN | L1 | tetrahedral-in | -0.447 | 0.157 | 1.038 |
| TiN | L1 | near N | -0.451 | 0.161 | 1.038 |
| TiN | L1 | vacancy centre | -0.453 | 0.163 | 1.038 |

## Sequential H-incorporation data

**Table S12:** Bulk H-incorporation sequence for the three metal-vacancy environments in TiN and CrN. $E^{H_2}_{\text{bind},n}$ is the incremental binding energy relative to $\frac{1}{2}H_2$, and $E^{H_i}_{\text{bind},n}$ is the corresponding transfer energy from the lowest-energy bulk interstitial H state. The listed state at each H content is the lowest energy relaxed configuration identified in the sampled set.

| Material | Defect | $n_{\text{H}}$ | $E^{H_2}_{\text{bind},n}$ (eV) | $E^{H_i}_{\text{bind},n}$ (eV) | local H environment |
|---|---|---|---|---|---|
| TiN | $V_{\text{Ti}}$ | 1 | -0.297 | 1.991 | N-H like |
| TiN | $V_{\text{Ti}}$ | 2 | -0.436 | 1.851 | 2 N-H like |
| TiN | $V_{\text{Ti}}$ | 3 | -0.838 | 1.449 | 3 N-H like |
| TiN | $V_{\text{Ti}}$ | 4 | -0.967 | 1.320 | 4 N-H like |
| TiN | $V_{\text{Ti}}$ | 5 | -1.159 | 1.128 | 5 N-H like |
| TiN | $V_{\text{Ti}}$ | 6 | -1.278 | 1.009 | 6 N-H like |
| TiN | $V_{\text{Ti}} + \text{O}_{\text{N}}$ | 1 | -0.310 | 1.977 | N-H like |
| TiN | $V_{\text{Ti}} + \text{O}_{\text{N}}$ | 2 | -0.657 | 1.631 | 2 N-H like |
| TiN | $V_{\text{Ti}} + \text{O}_{\text{N}}$ | 3 | -0.787 | 1.500 | 3 N-H like |
| TiN | $V_{\text{Ti}} + \text{O}_{\text{N}}$ | 4 | -1.037 | 1.250 | 4 N-H like |
| TiN | $V_{\text{Ti}} + \text{O}_{\text{N}}$ | 5 | -1.166 | 1.121 | 4 N-H like + metal-vacancy-associated H |
| TiN | $V_{\text{Ti}} + \text{O}_{\text{N}}$ | 6 | -1.005 | 1.282 | 5 N-H like + metal-vacancy-associated H |
| TiN | $V_{\text{Ti}} + V_{\text{N}}$ | 1 | +0.651 | 2.938 | mixed/vacancy-associated |
| TiN | $V_{\text{Ti}} + V_{\text{N}}$ | 2 | -0.329 | 1.959 | mixed/vacancy-associated + N-H like |
| TiN | $V_{\text{Ti}} + V_{\text{N}}$ | 3 | -0.730 | 1.557 | 2 N-H like + $V_{\text{N}}$-associated H |
| TiN | $V_{\text{Ti}} + V_{\text{N}}$ | 4 | -0.839 | 1.448 | short H-H pair + N-H like + $V_{\text{N}}$-associated H |
| TiN | $V_{\text{Ti}} + V_{\text{N}}$ | 5 | -0.830 | 1.457 | short H-H pair + 2 N-H like + $V_{\text{N}}$-associated H |
| TiN | $V_{\text{Ti}} + V_{\text{N}}$ | 6 | -1.165 | 1.122 | short H-H pair + 3 N-H like + $V_{\text{N}}$-associated H |
| CrN | $V_{\text{Cr}}$ | 1 | +1.180 | 3.165 | N-H like |
| CrN | $V_{\text{Cr}}$ | 2 | +0.948 | 2.932 | 2 N-H like |
| CrN | $V_{\text{Cr}}$ | 3 | +0.519 | 2.504 | 3 N-H like |
| CrN | $V_{\text{Cr}}$ | 4 | -0.623 | 1.362 | 4 N-H like |
| CrN | $V_{\text{Cr}}$ | 5 | -0.935 | 1.050 | 5 N-H like |
| CrN | $V_{\text{Cr}}$ | 6 | -1.530 | 0.455 | 6 N-H like |
| CrN | $V_{\text{Cr}} + \text{O}_{\text{N}}$ | 1 | +1.195 | 3.180 | N-H like |
| CrN | $V_{\text{Cr}} + \text{O}_{\text{N}}$ | 2 | +0.800 | 2.785 | 2 N-H like |
| CrN | $V_{\text{Cr}} + \text{O}_{\text{N}}$ | 3 | -0.427 | 1.558 | 3 N-H like |
| CrN | $V_{\text{Cr}} + \text{O}_{\text{N}}$ | 4 | -0.754 | 1.231 | 4 N-H like |
| CrN | $V_{\text{Cr}} + \text{O}_{\text{N}}$ | 5 | -1.174 | 0.811 | 5 N-H like |

| Material | Defect | $n_{\mathrm{H}}$ | $E_{\mathrm{bind},n}^{H_2}$ (eV) | $E_{\mathrm{bind},n}^{H_i}$ (eV) | local H environment |
| --- | --- | --- | --- | --- | --- |
| CrN | $V_{\mathrm{Cr}} + \mathrm{O_N}$ | 6 | -0.936 | 1.049 | 5 N-H like + metal-vacancy-associated H |
| CrN | $V_{\mathrm{Cr}} + V_{\mathrm{N}}$ | 1 | +1.096 | 3.080 | N-H like |
| CrN | $V_{\mathrm{Cr}} + V_{\mathrm{N}}$ | 2 | +1.023 | 3.008 | N-H like + metal/vacancy-associated H |
| CrN | $V_{\mathrm{Cr}} + V_{\mathrm{N}}$ | 3 | -0.151 | 1.834 | 2 N-H like + $V_{\mathrm{N}}$-associated H |
| CrN | $V_{\mathrm{Cr}} + V_{\mathrm{N}}$ | 4 | -0.402 | 1.583 | 3 N-H like + $V_{\mathrm{N}}$-associated H |
| CrN | $V_{\mathrm{Cr}} + V_{\mathrm{N}}$ | 5 | -0.756 | 1.229 | 4 N-H like + $V_{\mathrm{N}}$-associated H |
| CrN | $V_{\mathrm{Cr}} + V_{\mathrm{N}}$ | 6 | -1.196 | 0.789 | 5 N-H like + $V_{\mathrm{N}}$-associated H |

**Table S13:** Lowest-energy configurations obtained during sequential H incorporation at surface ($L0$) vacancy environments. $E_{\mathrm{bind},n}^{H_2}$ is referenced to $\frac{1}{2}E(\mathrm{H_2})$ and $E_{\mathrm{bind},n}^{\mathrm{surf}}$ to the lowest-energy H state on the corresponding pristine surface. At $V_{\mathrm{Ti}}^{L0}$, the lowest-energy sampled configurations contain a molecular $\mathrm{H_2}$ species from two through five H atoms.

| Material | Defect | $n_{\mathrm{H}}$ | $E_{\mathrm{bind},n}^{H_2}$ (eV) | $E_{\mathrm{bind},n}^{\mathrm{surf}}$ (eV) | local H environment |
| --- | --- | --- | --- | --- | --- |
| TiN | $V_{\mathrm{Ti}}^{L0}$ | 1 | -0.438 | -0.109 | N-H like |
| TiN | $V_{\mathrm{Ti}}^{L0}$ | 2 | +0.510 | +0.839 | molecular $\mathrm{H_2}$ |
| TiN | $V_{\mathrm{Ti}}^{L0}$ | 3 | +0.309 | +0.638 | molecular $\mathrm{H_2}$ + N-H like |
| TiN | $V_{\mathrm{Ti}}^{L0}$ | 4 | +0.212 | +0.541 | molecular $\mathrm{H_2}$ + 2 N-H like |
| TiN | $V_{\mathrm{Ti}}^{L0}$ | 5 | +0.049 | +0.378 | molecular $\mathrm{H_2}$ + 3 N-H like |
| TiN | $V_{\mathrm{Ti}}^{L0} + \mathrm{O_N}$ | 1 | +0.308 | +0.637 | N-H like |
| TiN | $V_{\mathrm{Ti}}^{L0} + \mathrm{O_N}$ | 2 | +0.102 | +0.431 | 2 N-H like |
| TiN | $V_{\mathrm{Ti}}^{L0} + \mathrm{O_N}$ | 3 | -0.680 | -0.351 | 3 N-H like |
| TiN | $V_{\mathrm{Ti}}^{L0} + \mathrm{O_N}$ | 4 | +0.752 | +1.081 | molecular $\mathrm{H_2}$ + 2 N-H like |
| TiN | $V_{\mathrm{Ti}}^{L0} + \mathrm{O_N}$ | 5 | -0.392 | -0.063 | molecular $\mathrm{H_2}$ + 3 N-H like |
| TiN | $V_{\mathrm{Ti}}^{L0} + V_{\mathrm{N}}$ | 1 | +0.933 | +1.262 | $V_{\mathrm{N}}$-associated H |
| TiN | $V_{\mathrm{Ti}}^{L0} + V_{\mathrm{N}}$ | 2 | +0.300 | +0.629 | N-H like + $V_{\mathrm{N}}$-associated H |
| TiN | $V_{\mathrm{Ti}}^{L0} + V_{\mathrm{N}}$ | 3 | -0.178 | +0.151 | N-H like + $V_{\mathrm{N}}$-associated + metal-associated H |
| TiN | $V_{\mathrm{Ti}}^{L0} + V_{\mathrm{N}}$ | 4 | +0.063 | +0.392 | 2 N-H like + $V_{\mathrm{N}}$-associated + metal-associated H |
| TiN | $V_{\mathrm{Ti}}^{L0} + V_{\mathrm{N}}$ | 5 | +0.381 | +0.710 | molecular $\mathrm{H_2}$ + 2 N-H like + $V_{\mathrm{N}}$-associated H |
| CrN | $V_{\mathrm{Cr}}^{L0}$ | 1 | +0.907 | +0.832 | N-H like |
| CrN | $V_{\mathrm{Cr}}^{L0}$ | 2 | +1.542 | +1.467 | 2 N-H like |
| CrN | $V_{\mathrm{Cr}}^{L0}$ | 3 | +1.440 | +1.365 | 3 N-H like |
| CrN | $V_{\mathrm{Cr}}^{L0}$ | 4 | +0.787 | +0.712 | 4 N-H like |

**Table S14:** Low-lying competing configurations used to identify short H-H pair formation in the bulk and molecular $H_2$ formation at the surface. $\Delta E$ is relative to the lowest-energy configuration identified at the same H content.

| Region | Material/defect | $n_{\mathrm{H}}$ | $\Delta E$ (eV) | Comparison |
| --- | --- | --- | --- | --- |
| Bulk | TiN $V_{\mathrm{Ti}} + V_{\mathrm{N}}$ | 4 | 0.033 | Best fully atomic four H state above the lowest-energy four H state containing a short H-H pair |
| Bulk | TiN $V_{\mathrm{Ti}} + V_{\mathrm{N}}$ | 5 | $\sim$0.001 | five H states obtained independently from atomic and short H-H pair four H starting configurations; both relax to essentially the same final structure containing a short H-H pair |
| Surface | TiN $V_{\mathrm{Ti}}^{L0}$ | 2 | 0.303 | Atomic two-N-H state above the molecular $H_2$ two H state |
| Surface | TiN $V_{\mathrm{Ti}}^{L0}$ | 3 | 0.508 | Atomic three-N-H state above the molecular $H_2$ three H state |
| Surface | TiN $V_{\mathrm{Ti}}^{L0}$ | 4 | 1.145 | Atomic four-N-H state above the molecular $H_2$ four H state |
| Surface | TiN $V_{\mathrm{Ti}}^{L0} + \mathrm{O}_{\mathrm{N}}$ | 4 | 1.252 | Fully atomic four-N-H state above the molecular $H_2$ four H state |
| Surface | TiN $V_{\mathrm{Ti}}^{L0} + \mathrm{O}_{\mathrm{N}}$ | 4 | 1.642 | O-H containing state above the molecular $H_2$ four-H minimum |
| Surface | TiN $V_{\mathrm{Ti}}^{L0} + V_{\mathrm{N}}$ | 5 | 0.381 | Lowest atomic five-H competitor above the molecular $H_2$ five H state |
| Surface | CrN $V_{\mathrm{Cr}}^{L0} + \mathrm{O}_{\mathrm{N}}$ | 5 | 0.191 | Fully atomic five H state above the molecular $H_2$ five H state |
| Surface | CrN $V_{\mathrm{Cr}}^{L0} + \mathrm{O}_{\mathrm{N}}$ | 5 | 0.877 | Lowest O-H containing five H state above the molecular $H_2$ five H state |

| Material | Defect | $n_{\mathrm{H}}$ | $E_{\mathrm{bind},n}^{H_2}$ (eV) | $E_{\mathrm{bind},n}^{\mathrm{surf}}$ (eV) | local H environment |
| --- | --- | --- | --- | --- | --- |
| CrN | $V_{\mathrm{Cr}}^{L0}$ | 5 | +0.714 | +0.639 | 5 N-H like |
| CrN | $V_{\mathrm{Cr}}^{L0} + \mathrm{O}_{\mathrm{N}}$ | 1 | +1.726 | +1.651 | N-H like |
| CrN | $V_{\mathrm{Cr}}^{L0} + \mathrm{O}_{\mathrm{N}}$ | 2 | +1.502 | +1.427 | 2 N-H like |
| CrN | $V_{\mathrm{Cr}}^{L0} + \mathrm{O}_{\mathrm{N}}$ | 3 | +0.900 | +0.825 | 3 N-H like |
| CrN | $V_{\mathrm{Cr}}^{L0} + \mathrm{O}_{\mathrm{N}}$ | 4 | -0.177 | -0.252 | 4 N-H like |
| CrN | $V_{\mathrm{Cr}}^{L0} + \mathrm{O}_{\mathrm{N}}$ | 5 | +0.243 | +0.168 | molecular $H_2$ + 3 N-H like |
| CrN | $V_{\mathrm{Cr}}^{L0} + V_{\mathrm{N}}$ | 1 | +1.670 | +1.595 | N-H like |
| CrN | $V_{\mathrm{Cr}}^{L0} + V_{\mathrm{N}}$ | 2 | +0.963 | +0.888 | N-H like + $V_{\mathrm{N}}$-associated H |
| CrN | $V_{\mathrm{Cr}}^{L0} + V_{\mathrm{N}}$ | 3 | +0.077 | +0.002 | 2 N-H like + $V_{\mathrm{N}}$-associated H |
| CrN | $V_{\mathrm{Cr}}^{L0} + V_{\mathrm{N}}$ | 4 | +0.912 | +0.837 | 3 N-H like + $V_{\mathrm{N}}$-associated H |
| CrN | $V_{\mathrm{Cr}}^{L0} + V_{\mathrm{N}}$ | 5 | +0.911 | +0.836 | 4 N-H like + $V_{\mathrm{N}}$-associated H |

## Hirshfeld population descriptors with increasing H content

**Table S15:** Hirshfeld net charge on substitutional $O_N$ during sequential H incorporation in the corresponding $V_{TM} + O_N$ complexes. Values are population-analysis descriptors in units of $e$ and are not formal oxidation states.

| $n_H$ | Bulk CrN | Bulk TiN | Surface CrN | Surface TiN |
|---|---|---|---|---|
| 0 | +0.493 | +0.470 | +0.396 | +0.361 |
| 1 | +0.486 | +0.466 | +0.385 | +0.352 |
| 2 | +0.450 | +0.437 | +0.349 | +0.325 |
| 3 | +0.410 | +0.402 | +0.309 | +0.303 |
| 4 | +0.386 | +0.380 | +0.300 | +0.285 |
| 5 | +0.306 | +0.396 | +0.308 | +0.317 |
| 6 | +0.377 | +0.373 | - | - |

**Table S16:** Maximum absolute local Cr Hirshfeld spin moment with increasing H content. The local Cr set comprises Cr atoms within 3.5 Å of the metal-vacancy position. Values are in $\mu_B$.

**Bulk CrN**

| $n_H$ | $V_{Cr}$ | $V_{Cr}+O_N$ | $V_{Cr}+V_N$ |
|---|---|---|---|
| 0 | 2.823 | 2.847 | 3.004 |
| 1 | 2.857 | 2.852 | 3.011 |
| 2 | 2.855 | 2.866 | 2.854 |
| 3 | 2.866 | 2.872 | 2.869 |
| 4 | 2.875 | 2.885 | 3.548 |
| 5 | 2.886 | 2.913 | 3.542 |
| 6 | 2.903 | 2.896 | 3.517 |

**Surface CrN**

| $n_H$ | $V_{Cr}$ | $V_{Cr}+O_N$ | $V_{Cr}+V_N$ |
|---|---|---|---|
| 0 | 2.896 | 2.920 | 3.183 |
| 1 | 2.889 | 2.933 | 3.276 |
| 2 | 2.894 | 2.932 | 2.914 |
| 3 | 2.916 | 2.930 | 2.923 |
| 4 | 3.766 | 3.755 | 3.756 |
| 5 | 3.766 | 3.757 | 3.783 |

**Table S17:** Representative Hirshfeld H charges for short H-H pairs in the bulk, molecular $H_2$ at the surface, and localised atomic-H states. Mean charges are reported for H atoms assigned to the indicated environment.

| Region | Defect/state | $n_H$ | $\langle q_H \rangle_{H-H}$ ($e$) | $\langle q_H \rangle_{N-H}$ ($e$) | Note |
|---|---|---|---|---|---|
| Bulk | TiN $V_{Ti} + V_N$ | 4 | +0.386 | +0.557 | short H-H pair |
| Bulk | TiN $V_{Ti} + V_N$ | 5 | +0.381 | +0.545 | short H-H pair |
| Bulk | TiN $V_{Ti} + V_N$ | 6 | +0.370 | +0.532 | short H-H pair |
| Surface | TiN $V_{Ti}^{L0}$ | 2 | +0.188 | - | molecular $H_2$, $d_{H-H} = 0.733$ Å |
| Surface | TiN $V_{Ti}^{L0}$, atomic competitor | 2 | - | +0.560 | Two N-H like H atoms |
| Surface | CrN $V_{Cr}^{L0} + O_N$ | 5 | +0.153 | +0.526 | molecular $H_2$ + 3 N-H like H |
| Surface | TiN $V_{Ti}^{L0} + O_N$ | 5 | +0.178 | +0.531 | molecular $H_2$ + 3 N-H like H |
| Surface | TiN $V_{Ti}^{L0} + V_N$ | 5 | +0.408 | +0.537 | molecular $H_2$, $d_{H-H} = 0.763$ Å |


\end{document}